\documentclass[aps, two column,superscriptaddress,longbibliography,nofootinbib]{revtex4-2}
\usepackage{physics}
\usepackage{amsmath,amssymb,amsthm,amstext,mathrsfs}
\usepackage[colorlinks=true,citecolor=blue,urlcolor=blue]{hyperref}
\usepackage{comment}
\usepackage[pdftex]{graphicx}
\usepackage{enumerate}
\usepackage{times,txfonts}
\usepackage{multirow}
\usepackage[table]{xcolor}
\definecolor{RoyalBlue}{RGB}{65,105,225}
\definecolor{BrickRed}{RGB}{156,20,20}
\definecolor{ForestGreen}{RGB}{34,139,34}
\usepackage{braket}
\usepackage{enumitem}
\usepackage{svg}
\usepackage{tikz}
\usetikzlibrary{arrows.meta}
\usepackage{natbib}
\usepackage{amsmath,blkarray}
\usepackage{mathtools}
\usepackage{latexsym}
\usepackage{tabularx, booktabs}
\usepackage{graphics,epstopdf}
\usepackage{graphicx, lipsum}
\usepackage{amsfonts,dsfont}
\usepackage{subcaption}
\usepackage{capt-of}
\usepackage{enumerate}
\usepackage{color,soul}
\usepackage{tikz}
\usepackage{placeins}

\newcommand{\be}{\begin{equation}}
\newcommand{\ee}{\end{equation}}
\newcommand{\ba}{\begin{eqnarray}}
\newcommand{\ea}{\end{eqnarray}}

\newcommand{\half}{\frac{1}{2}}

\newtheorem{definition}{Definition}
\newtheorem{proposition}{Proposition}

\newtheorem{theorem}{Theorem}
\newtheorem{lemma}{Lemma}

\definecolor{ss}{RGB}{250,80,220}

\begin{document}

\title{ Full characterization of classicality in minimal no-input causal network: A noise-robust witness}

\author{Saurabh Sihag}
\email{saurabhsihag2040@gmail.com}
\affiliation{Department of Physics, Indian Institute of Technology Hyderabad, Telangana-502284, India}
\author{Partha Patra}
\email{parthapatra144@gmail.com}
\affiliation{Centre for Interdisciplinary Programs, Indian Institute of Technology Hyderabad, Telangana-502284, India}
\author{A. K. Pan}
\email{akp@phy.iith.ac.in}
\affiliation{Department of Physics, Indian Institute of Technology Hyderabad, Telangana-502284, India}

\begin{abstract}
A central challenge in quantum foundations is to identify the simplest causal structures for which no classical model can reproduce the observed quantum correlations. The minimal no-input causal network features two independent sources and three parties with no freedom of choice on measurement settings. However, due to the non-convexity of the classical correlations arising from source independence, even modern techniques such as inflation and quadratic programming possess significant limitations to fully characterize the classicality. On the other hand, finding analytical proofs of non-classicality or deriving a witness is notoriously challenging. In this work, we fully characterize the classical correlations by constructing a deterministic classical causal model for the minimal no-input  causal network. We further show that the classicality characterization problem can be mapped to an equivalent supply-demand feasibility problem on a complete bipartite graph, yielding necessary and sufficient conditions for classicality. Furthermore, we derive a closed-form causal witness whose classical bound is proven analytically.  We derive a family of quantum distributions for which the quantum value of the witness that surpasses the classical bound. Finally, we demonstrate that the noise threshold required for realizing the quantum advantage is achievable in current experimental platforms, thereby making the protocol readily testable.
\end{abstract}
\maketitle

\section{Introduction}
The Bell's theorem~\cite{Bell1964}, a foundational milestone in physics, established the impossibility of explaining quantum correlations between distant systems via classical local realistic theory -- a phenomenon known as Bell nonlocality. Beyond its foundational interest, Bell nonlocality  has become a key resource for quantum technologies, specifically device independent applications\cite{Mayers2004,Sarkar_2026,Sasmal_2026}, key distribution~\cite{Gisin2002QKD,Wooltorton2024}, and  randomness generation~\cite{Pironio2010,Wooltorton2022,Paul2026Robustself-testingandcertifiedrandomnessbasedonanarbitrary-inputBellinequality}. Over the decades this theorem has been generalized to multi-party, multi-input, and multi-output scenarios~\cite{Mermin1990,Svetlichny1987,Werner2001,Sarkar_2026,paul2026genuinemultipartitenonlocalityarbitrary}.   

The standard single-source Bell framework has also been extended to more intricate causal networks involving multiple independent sources~\cite{Branciard2010,Branciard2012,Fritz_2012,Tavakoli_2014,Sneha_2021,Tavakoli_2021,Pozas-Kerstjens2023,Tavakoli_2022}.  Correlations in such multi-source networks also allow device-independent certification of quantum states and measurements, with source independence as the only built-in assumption \cite{Brunner_2022,Pan2025,Sarkar_2026}. In this context, causal networks in the no-input framework\cite{Fritz_2012,Gisin_2019,Renou2019,Pozas_2023,Brunner2023,gitton2025elegantjointmeasurementnonclassical, Lauand2023} are especially nontrivial. Unlike Bell scenarios or conventional network scenarios, in no-input framework, witnessing nonclassicality does not rely on the choice of measurement settings. A prominent example is the triangle network, in which three independent sources distribute systems to three parties~\cite{Evans_2016,Fritz_2012,Renou2019}. In another no-input causal network features only two sources, referred to as unrelated confounders (UC) scenario,  nonclassicality was originally demonstrated only for post quantum correlations~\cite{Lauand2023,Camillo2024}, and recently it is studied ~\cite{Lauand2025} to cover quantum correlations as well .

\begin{figure}
\centering
\definecolor{ucQuantum}{HTML}{0072B2}
\definecolor{ucClassical}{HTML}{D55E00}
\definecolor{ucInk}{HTML}{2B2B2B}
\definecolor{ucEdge}{HTML}{4D4D4D}
\definecolor{ucOuterFill}{HTML}{E6F0F8}
\definecolor{ucBobFill}{HTML}{FBEDE3}
\definecolor{ucSrcFill}{HTML}{CCE3F0}
\begin{tikzpicture}[
  >=stealth,
  line cap=round,
  line join=round,
  thick,
  font=\small,
  scale=0.95,
  every node/.style={inner sep=2pt},
  party/.style={draw=ucEdge, rounded corners=3pt, minimum width=10mm, minimum height=10mm, line width=0.7pt, text=ucInk},
  source/.style={draw=ucQuantum, circle, minimum size=10mm, line width=0.8pt, text=ucInk},
  corr/.style={line width=1.0pt, draw=ucQuantum},
  msg/.style={->, line width=0.8pt, draw=ucClassical},
  set/.style={->, semithick, draw=ucInk}
]

\node[party, fill=ucOuterFill] (A) at (0,0) {Alice};
\node[party, fill=ucBobFill]   (B) at (3,0) {Bob};
\node[party, fill=ucOuterFill] (C) at (6,0) {Charlie};

\node[source, fill=ucSrcFill] (S1) at (1.5,1.8) {$S_1$};
\node[source, fill=ucSrcFill] (S2) at (4.5,1.8) {$S_2$};

\draw[corr] (S1) to[bend right=10] (A);
\draw[corr] (S1) to[bend left=10]  (B);
\draw[corr] (S2) to[bend right=10] (B);
\draw[corr] (S2) to[bend left=10]  (C);

\draw[msg] (B.south) .. controls +(-0.9,-0.8) and +( 0.9,-0.2) .. node[pos=0.80, below=2pt, text=ucClassical] {$b$} (A.east);
\draw[msg] (B.south) .. controls +( 0.9,-0.8) and +(-0.9,-0.2) .. node[pos=0.80, below=2pt, text=ucClassical] {$b$} (C.west);

\draw[set] ([yshift=-2pt]A.south) -- node[midway, below=14pt, text=ucInk] {$a\in\{+1,-1\}$} ++(0,-0.80);
\draw[set] ([yshift=-2pt]B.south) -- node[midway, below=14pt, text=ucInk] {$b\in\{+1,-1\}$} ++(0,-0.80);
\draw[set] ([yshift=-2pt]C.south) -- node[midway, below=14pt, text=ucInk] {$c\in\{+1,-1\}$} ++(0,-0.80);
\end{tikzpicture}
\caption{The UC scenario: Two independent sources $S_1$ and $S_2$ distribute physical systems to Alice and Bob and to Bob and Charlie, respectively. The central party Bob performs a joint measurement and communicates his outcome $b$ to the edge parties Alice and Charlie.}
\label{fig:1}
\end{figure}
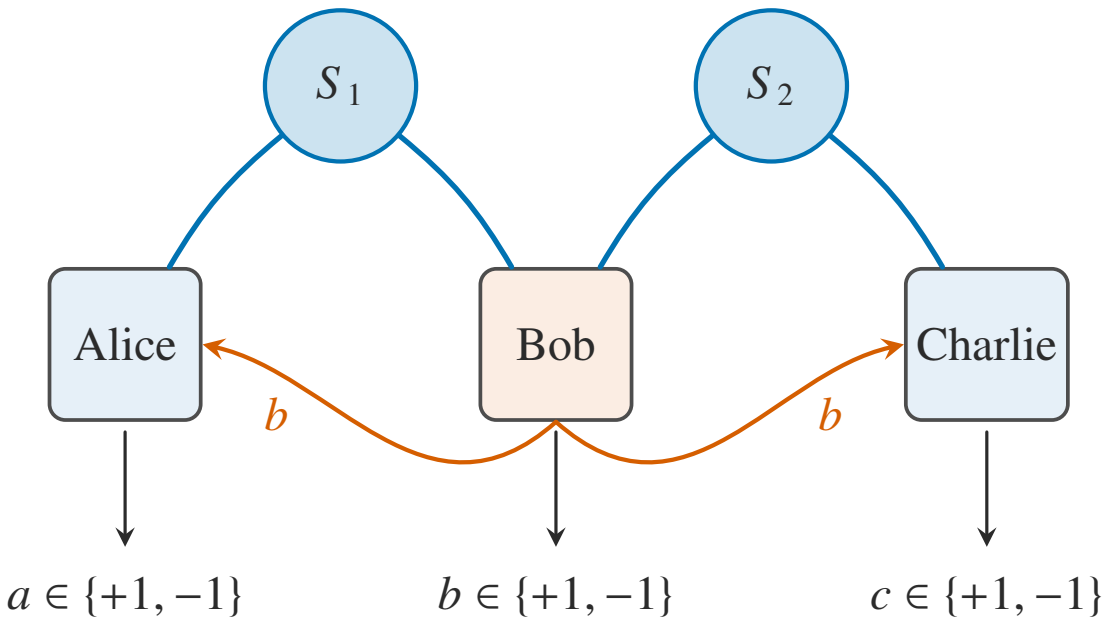

The UC scenario (depicted in Fig.\ref{fig:1}) illustrates a minimal no-input network setup that yields only eight probabilities. 
Nevertheless, characterizing nonclassicality in this scenario is challenging because source independence makes the classical set nonconvex \cite{Branciard2010}. In effect, the linear-programming method becomes inefficient and the convex data-driven relaxations such as the inflation technique\cite{WolfeSpekkensFritz+2019} scale poorly\cite{Lauand2023,Camillo2024}. Additionally, the absence of input leaves a narrow gap between the classical and quantum correlation spaces, making it highly nontrivial to capture the nonclassicality.

An effort towards revealing the non-classicality in UC scenario  has been made\cite{Lauand2025} by introducing two types of causal witnesses - the observational and interventional. However, the former has practical limitations and the latter has serious conceptual shortcomings.  The observational witness is tailored to a two-dimensional subspace of correlations by imposing stringent constraints. This makes the witness unfit for the experimental test, as in a noise model the constraints would not be satisfied. The extension of it to encompass the entire probability space requires heuristically weighted penalty functions. But, the resulting witness tolerates almost no noise, and therefore it is virtually impossible to  test in real experiment \cite{Lauand2025}. To improve the robustness to the noise, interventions\cite{Pearl_1995} have been introduced\cite{Lauand2025}, forcing the central node to an experimentally chosen value. Although this action is effective for an experimental test (tested in \cite{xiao2026observationquantumnonclassicalityfreedom}), but conceptually it is the opposite. The intervention eventually introduces a freedom-of-choice  assumption, and hence the test is beyond the no-input scenario.  Therefore, in the no-input UC scenario, constructing an experimentally noise robust witness based solely on observational data without intervention remains an open problem.

In this work, we aim to demonstrate the  nonclassicality in UC scenario solely from the observational probabilities devoid of any interventions, which is robust to the experimental noise. As already noted earlier, the non-convexity of the classical correlation set originating from the source independence added with the absence of input, makes the characterization of nonclassicality extremely challenging.  Therefore, formalization of a causal witness requires global optimization techniques, such as quadratic programming~\cite{Lauand2023,Lauand2025,Ala_n_2026}. However, the resulting bound of such a  witness holds only within solver tolerances, and optimization may not converge in practice. On the other hand, deriving a bound analytically is notoriously challenging, as indicated in \cite{Lauand2023,Camillo2024,Lauand2025}.

In contrast to the prevailing wisdom, we introduce an elegant causal witness in a no-input UC scenario whose lower bound is derived by using a fully analytical approach. We first identify all possible deterministic strategies that generate the classical correlation set.  We then construct our analytical witness defined on the full probability space, without imposing any constraint. We further derive the quantum value of the witness which surpasses the classical bound. We show that the quantum-classical separation is sufficiently large so that it remains robust to realistic noise  within reach of current experimental technology. Additionally, by recognizing the equivalence between the classical causal model and the complete bipartite graph, we establish the necessary and sufficient conditions for UC-classicality through the  supply-demand theorem for bipartite graphs\cite{Gale1957}. This adds a broader framework for characterizing classicality in other no-input networks. 

\section{Scenario} The no-input UC scenario\cite{Evans_2016,Lauand2023,Camillo2024,Lauand2025} involves three parties, Alice, Bob, and Charlie, and two independent bipartite sources, as shown in Fig.~\ref{fig:1}. Similar to the bilocal scenario\cite{Branciard2010}, Bob is the central party who shares two physical systems: one with Alice via source $S_{1}$ and another with Charlie via source $S_{2}$.  Bob performs a joint measurement on the composite system and communicates his outcomes to edge parties Alice and Charlie. According to the message received from Bob, the edge parties choose their measurement settings. Crucially, since these measurement choices are determined by internal variables instead of externally chosen inputs, any observed quantum advantage would demonstrate nonclassical behavior without requiring an assumption of freedom of choice.

In a classical causal model, two independent sources $S_1$ and $S_2$ produce the ontological variables $\alpha$ and $\beta$, respectively, according to the distributions $p(\alpha)$ and $p(\beta)$. The observed statistics $p(a,b,c)$ can be written as,
\begin{eqnarray}\label{eq:1}
    p(a,b,c) = \sum_{\alpha,\ \beta} p(\alpha)p( \beta) \, p(a, b, c | \alpha, \beta)
\end{eqnarray}

Using Bayes' rule, we obtain
{\small{\begin{eqnarray}\label{eq:2}
    p(a,b,c)= \sum_{\alpha,\ \beta} p(\alpha)p(\beta)\,p(a|b,c,\alpha,\beta)\ p(c|b,\alpha,\beta)p(b|\alpha,\beta)
\end{eqnarray}}}

The notion of local causality\cite{Bell1964} states that one party’s outcome depends only on their local measurement choice and the shared random variables. Therefore, in no-input UC scenario, Alice and Charlie's outcomes depend only on shared variables and the message from Bob. Mathematically, 
\begin{equation}\label{eq:3}
\begin{aligned}
  p(a|b,c,\alpha,\beta) = p(a|b,\alpha),\quad p(c|b,\alpha,\beta) = p(c\mid b,\beta).
\end{aligned}
\end{equation}
Substituting these relations into Eq.~\eqref{eq:2} yields,
\begin{equation}\label{eq:4}
    p(a,b,c) =\sum_{\alpha,\ \beta} p(\alpha)p(\beta) p(a | b,\alpha) \, p(b|\alpha, \beta)\, p(c |b,\beta)
\end{equation}

This establishes the classical causal framework of the correlations. Any distribution that is incompatible with this structure is considered nonclassical, which we refer to as UC nonclassical.

\section{General Deterministic Classical Causal Model} The classical causal structure in Eq.~\eqref{eq:4} can be explained with deterministic classical hidden-variable models where, the response functions $p(a|b, \alpha)$, $p(b|\alpha, \beta)$, and $p(c|b, \beta)$ are either $0$ or $1$. Since Alice’s response $p(a|b, \alpha)$ is deterministic, for every message $b$ she receives from Bob, any randomness in her outputs can be interpreted as part of the shared hidden variable $\alpha$ \cite{Fine_1982}. As both $a$ and $b$ are binary, only four deterministic strategies are enough to explain Alice's output. These four strategies partition the state space of $\alpha$ into four non-overlapping subsets, $\{\alpha_{i}\}$, where $i\in \{1,\dots,4\}$ and the corresponding response function becomes $p(a|\alpha_{i}, b) = \delta_{a,a_{ \alpha_{i}}(b)}$. Consequently, Eq.~\eqref{eq:4} can be rewritten as
\begin{equation}\label{eq:5}
p(a,b,c) = \sum_{i=1}^{4} p(\alpha_{i}) \delta_{a,a_{ \alpha_{i}}(b)} \Bigg(\sum_{\beta} p(\beta) p(b \mid \alpha_{i}, \beta) p (c \mid b, \beta)\Bigg).
\end{equation}
Similarly, for a fixed $i$, given  Bob and Charlie's response functions, $p(b|\alpha_{i}, \beta)$ and $p(c|b, \beta)$, any local randomness of their output $b$ and $c$ can be incorporated into the shared hidden variable $\beta$. For fixed cardinalities of $\lvert \alpha_{i} \rvert = 4$, $\lvert b \rvert = 2$, and $\lvert c \rvert = 2$, there are 60 distinct deterministic strategies in total (see Appendix~\ref{A} for further details). These strategies divide the state space of $\beta$ into 60 disjoint subsets, $\{\beta_{j}\}$, with $j\in \{1,\dots,60\}$, and corresponding  Bob and Charlie’s response function become  $p(b|\alpha_{i},\beta_j)=\delta_{b,b_{ \beta_{j}}(\alpha_i)}$ and $\ p(c|b, \beta_{j}) = \delta_{c,c_{\beta_{j}}(b)}$ respectively. Hence, we can write 
\begin{equation}\label{eq:6}
p(a,b,c) = \sum_{i=1}^{4} \sum_{j=1}^{60} p(\alpha_{i})   p(\beta_{j})\delta_{a,a_{\alpha_{i}}(b)}  \delta_{b,b_{\beta_{j}}(\alpha_i)} \delta_{c,c_{\beta_{j}}(b)}
\end{equation}
Any classical correlation $p(a,b,c)$ admits a decomposition as in Eq.~\eqref{eq:6}, whereas any correlation that cannot be expressed in this way is UC-nonclassical. Altogether, $240$ joint deterministic strategies satisfying $p(\alpha, \beta) = p(\alpha)p(\beta)$ are enough to reproduce any classical distribution.

\section{Causal Witness}
In a multi-source causal network, the set of classical correlations constitutes a non-convex semialgebraic set. In a no-input  causal network, every deterministic distribution is classical, because each party can simply ignore its sources and output a predetermined value. Any linear witness defined over the probability simplex attains its maximum at a vertex, which corresponds to a deterministic distribution. Consequently, in no-input scenario the classical bound of any linear witness coincides with its global maximum over the entire set of distributions. Hence, unlike in single-source Bell scenarios, no linear inequality can separate classical from non-classical correlations. Therefore, nonclassicality can only be revealed by nonlinear witnesses that can exploit the product structure imposed by source independence. However, this poses severe analytical and computational challenges in deriving a witness.  In this work, focusing on the UC scenario, we introduce a nonlinear witness and  analytically derive the classical bound as formalized in the following theorem,

\begin{theorem}\label{Theorem 2}
Consider the following functional (up to relabeling symmetries):
\begin{equation}\label{eq:7}
\mathcal{W}=2M\Bigl(R+D-2p(a_{-},b_{-},c_{+})-2m\Bigr)+G^{2},
\end{equation}
where $a_{\pm}$ is shorthand notation for $a=\pm 1$ (and similarly $b_{\pm}$ and $c_{\pm}$), and
\begin{equation*}
\begin{aligned}
R &:= 1-p(a_{+},b_{-},c_{+})-p(a_{-},b_{-},c_{-}),\\
D &:= \sqrt{R^{2}-4p(a_{+},b_{-},c_{+})\,p(a_{-},b_{-},c_{-})},\\
M &:= \max\bigl(p(a_{+},b_{+},c_{+}),\,p(a_{-},b_{+},c_{-})\bigr),\\
m &:= \min\bigl(p(a_{+},b_{+},c_{+}),\,p(a_{-},b_{+},c_{-})\bigr),\\
G &:= p(a_{+},b_{+},c_{-})+p(a_{-},b_{+},c_{+})+p(a_{+},b_{-},c_{-}).
\end{aligned}
\end{equation*}
For every behavior $\{p(a,b,c)\}$ that admits the UC causal model in Eq.~\eqref{eq:6}, $\mathcal{W}$ is real and satisfies $\mathcal{W}\ge 0$.
\end{theorem}

\begin{proof}[Sketch of the proof]
The proof is fully analytical but lengthy; therefore, we provide a sketch of it here. The detailed proof is deferred to Appendix~\ref{app:B}. The proof consists of two parts. In the first part, we prove that $\mathcal{W}$ is real, and in the second part we prove $\mathcal{W}\geq 0$. For the first part, we only have to prove, 
\begin{eqnarray}\label{eq:8}4p(a_{+},b_{-},c_{+})p(a_{-},b_{-},c_{-})\leq R^2 
\end{eqnarray}
which can be further  simplified as
\begin{equation}\label{eq:9}
    F:=\sqrt{p(a_{+},b_{-},c_{+})} + \sqrt{p(a_{-},b_{-},c_{-})} \leq 1.
\end{equation}
In Lemma~\textbf{1} of the Appendix~\ref{app:B} we prove that (up to the relabeling symmetries), the causal structure associated with Eq.~\eqref{eq:6} implies the bound $F\leq 1$.

To prove $\mathcal{W}\ge 0$, we partition the hidden-variable spaces into disjoint blocks. The Lemma~\textbf{2} in Appendix~\ref{app:B} establishes identities and inequalities that relate selected observed quantities to these block contributions, yielding a tight lower bound on the square-root term in the witness $\mathcal{W}$. Using normalization, we rewrite the witness so that, after applying Lemma~\textbf{2}, it is lower-bounded by the product of two nonnegative functions, implying $\mathcal{W}\ge 0$ for any distribution compatible with the UC causal model in Eq.~\eqref{eq:6}.
\end{proof}

\section{Quantum Distributions}
In quantum theory, sources $S_{1}$ and $S_{2}$ each distribute a two-qubit entangled state $\ket{\psi_{\phi_{i}}}=\sin\phi_{i}\ket{01}+\cos\phi_{i}\ket{10}$ (with $i\in\{1,2\}$) to Alice--Bob and Bob--Charlie, respectively. Consequently, the overall three-party state is the tensor product of these two bipartite states: $\ket{\psi}_{ABC} = \ket{\psi_{\phi_{1}}}_{AB_{1}} \otimes \ket{\psi_{\phi_{2}}}_{B_{2}C}$.
Upon receiving both qubits, Bob performs a two-outcome joint projective measurement on the composite system. The projectors are $\{\ket{\psi_{\theta}}\bra{\psi_{\theta}},\; I - \ket{\psi_{\theta}}\bra{\psi_{\theta}}\}$, corresponding to the outcomes $b\in \{b_+,b_-\}$, where
\begin{equation}\label{eq:11}
    \ket{\psi_{\theta}} = \sin\theta\ket{01}+\cos\theta\ket{10}.
\end{equation}
Bob then communicates the measurement outcome ($b\in\{b_{+},b_{-}\}$) to both Alice and Charlie. After receiving the message, Alice measures $w_{A}$, where
\begin{equation}\label{eq:12}
w_{A} = \begin{cases} 
\sigma_{x} & \text{if she gets } b_{+}\\ 
\sigma_{z} & \text{if she gets } b_{-}
\end{cases}
\end{equation}
and outputs $a\in \{a_+,a_-\}$ while Charlie measures $w_{C}$, where
\begin{equation}\label{eq:13}
w_{C} = \begin{cases} 
\cos{\chi}\sigma_{x} - \sin{\chi}\sigma_{z} & \text{if he gets } b_{+}\\ 
\sin{\chi}\sigma_{x} +
\cos{\chi}\sigma_{z} & \text{if he gets } b_{-}
\end{cases}
\end{equation}
 and $c\in\{c_{+},c_{-}\}$. The joint probability $p_Q(a,b,c)$ is then given by
\begin{equation}\label{eq:14}
p_Q(a,b,c)
=
\mathrm{Tr}
\!\left[
\left(
\Pi_{a \mid b}
\otimes
\Pi_{b}
\otimes
\Pi_{c \mid b}
\right)
\ket{\psi}\bra{\psi}_{ABC}
\right].
\end{equation}
By using Eqs.~\eqref{eq:11}--\eqref{eq:13} from Eq.~\eqref{eq:14}, we obtain the eight probabilities as
\begin{figure*}[t]
    \centering
    \begin{subfigure}[t]{0.32\textwidth}
        \centering
        \includegraphics[width=\linewidth]{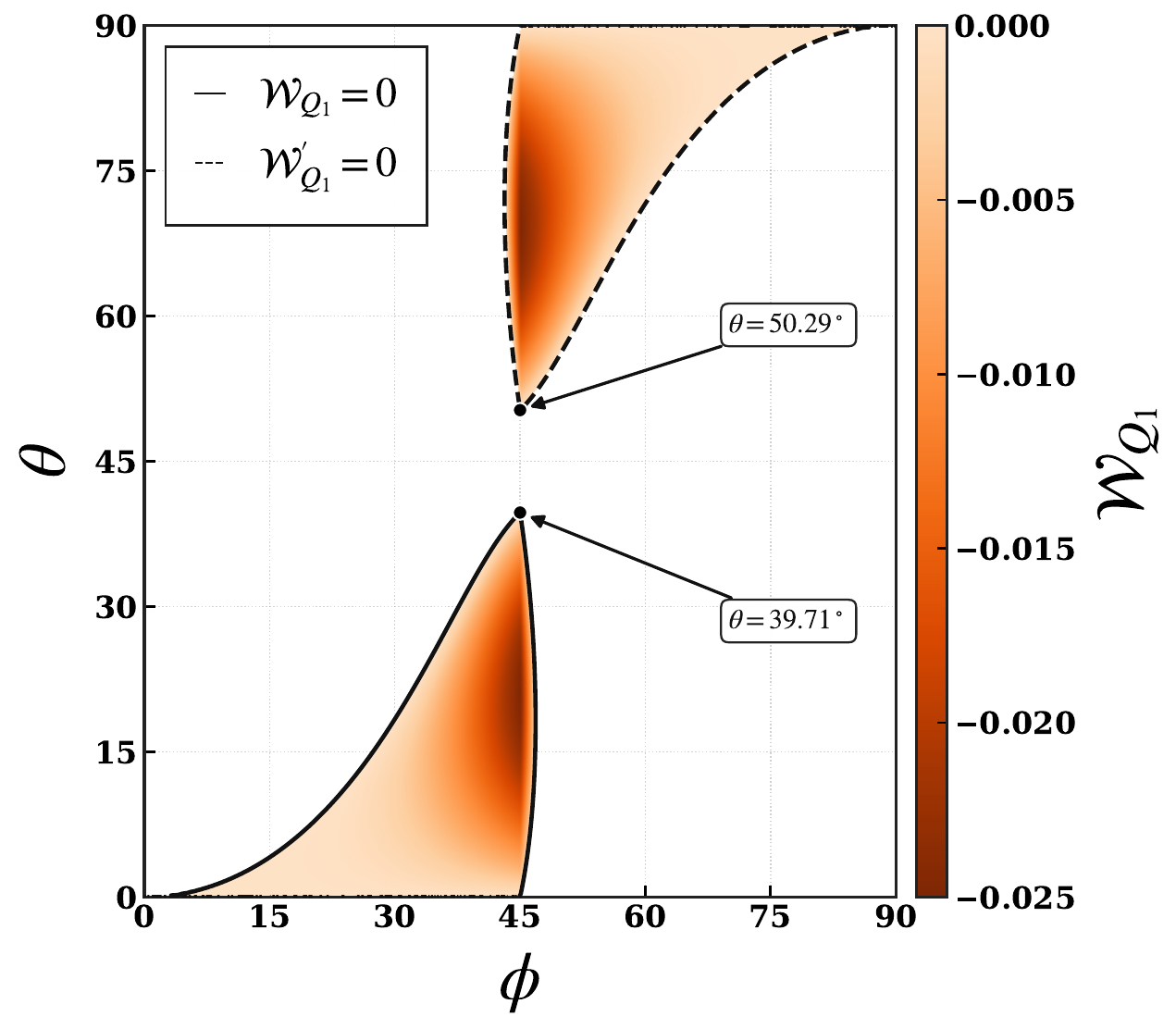}
        \caption{}\label{fig:2a}
    \end{subfigure}\hfill
    \begin{subfigure}[t]{0.32\textwidth}
        \centering
        \includegraphics[width=\linewidth]{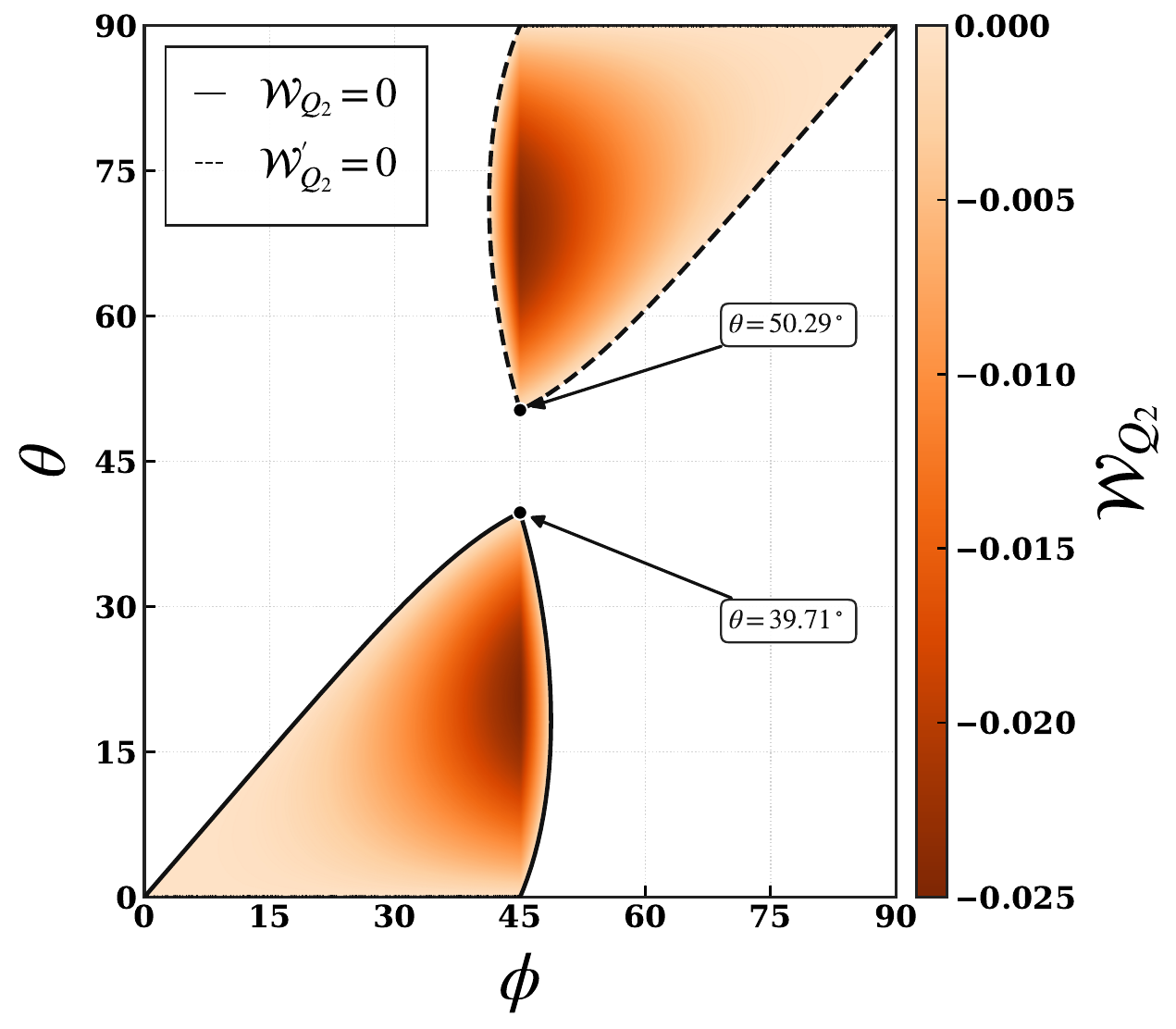}
        \caption{}\label{fig:2b}
    \end{subfigure}\hfill
    \begin{subfigure}[t]{0.32\textwidth}
        \centering
        \includegraphics[width=\linewidth]{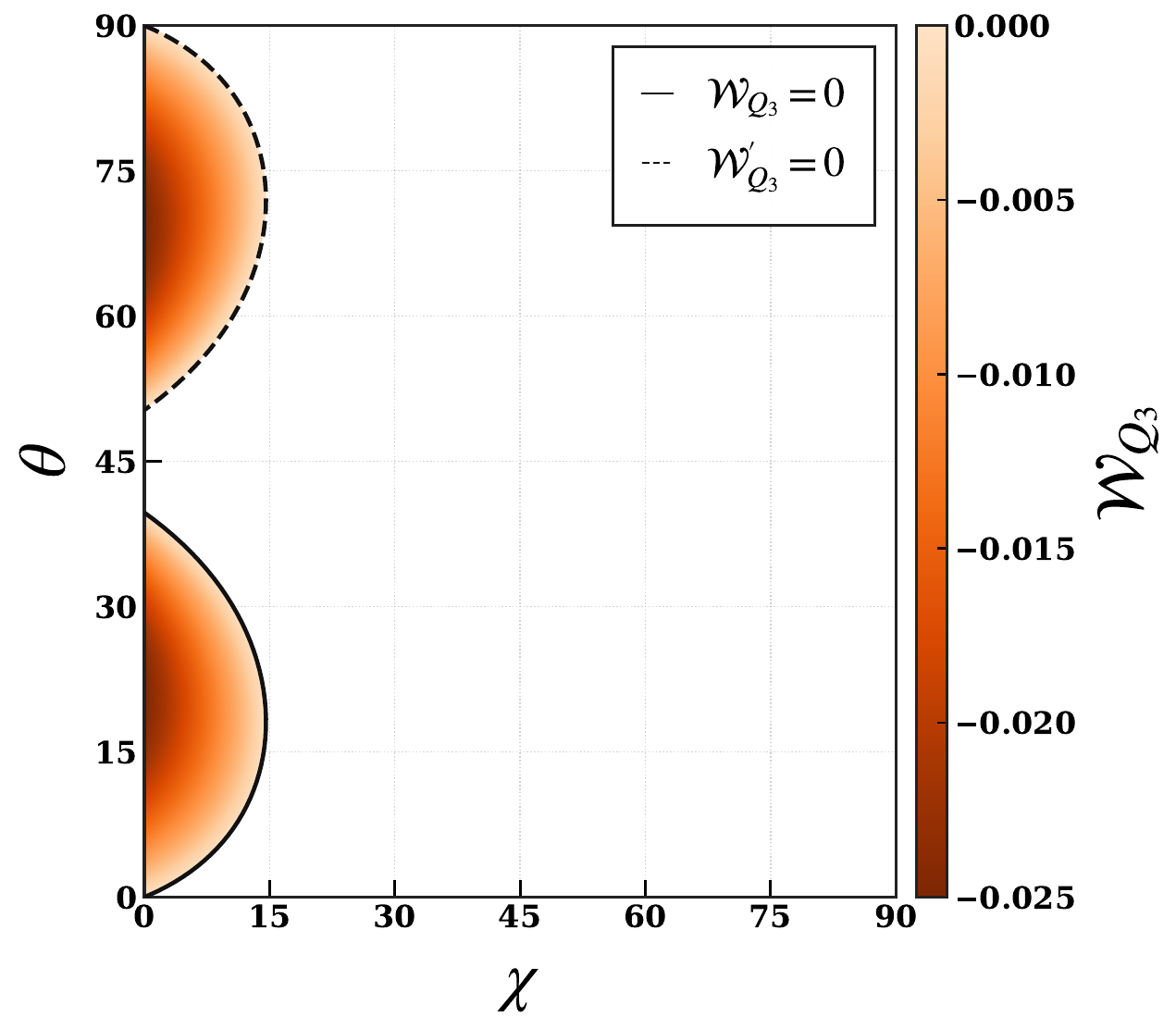}
        \caption{}\label{fig:3a}
    \end{subfigure}

    \caption{Illustration of the violation of the witness: (a) violation across the entire $\phi$--$\theta$ domain. The white region yields positive values of $\mathcal{W}_{Q_{1}}$. (b) across the $\phi$--$\theta$ domain, with one state maximally entangled and the other specified by $\phi$. (c) violation across the $\chi$--$\theta$ domain when Alice's and Charlie's measurements are asymmetric.}
    \label{fig:2}
\end{figure*}
\begin{widetext}
\begin{equation}\label{eq:15}
\begin{aligned}
p_{Q}(a_{+},b_{+},c_{\pm}) &= \frac{1}{4}\Big[\sin \phi_{1} \sin \phi_{2} \cos\theta\big(\cos\tfrac{\chi}{2} + c_{\pm}\sin\tfrac{\chi}{2}\big) + \cos \phi_{1} \cos \phi_{2} \sin\theta\big(c_{\pm}\cos\tfrac{\chi}{2} - \sin\tfrac{\chi}{2}\big)\Big]^2 \\[2mm]
p_{Q}(a_{-},b_{+},c_{\pm}) &= \frac{1}{4}\Big[\sin \phi_{1} \sin \phi_{2} \cos\theta\big(\cos\tfrac{\chi}{2} + c_{\pm}\sin\tfrac{\chi}{2}\big) - \cos \phi_{1} \cos \phi_{2} \sin\theta\big(c_{\pm}\cos\tfrac{\chi}{2} - \sin\tfrac{\chi}{2}\big)\Big]^2 \\[2mm]
p_{Q}(a_{+},b_{-},c_{\pm}) &= \frac{\sin^2 \phi_{1}}{2}\Big[\sin^2 \phi_{2} \sin^2\theta + \cos^2 \phi_{2} - c_{\pm}\big(\sin^2 \phi_{2} \sin^2\theta - \cos^2 \phi_{2}\big)\cos\chi\Big] \\[2mm]
p_{Q}(a_{-},b_{-},c_{\pm}) &= \frac{\cos^2 \phi_{1}}{2}\Big[\sin^2 \phi_{2} + \cos^2 \phi_{2} \cos^2\theta - c_{\pm}\big(\sin^2 \phi_{2} - \cos^2 \phi_{2} \cos^2\theta\big)\cos\chi\Big]
\end{aligned}
\end{equation} 
\end{widetext}

We now evaluate the witness in Eq.~\eqref{eq:7} for three families of quantum distributions,
$p_{Q_1}$, $p_{Q_2}$, and $p_{Q_3}$:
(I) for $p_{Q_1}$ we take  symmetric states, $\phi_1=\phi_2=\phi$ and $\chi=0^{\circ}$;
(II) for $p_{Q_2}$ asymmetric states, $\phi_1=45^{\circ}$, $\phi_2=\phi$, and $\chi=0^{\circ}$;
(III) for $p_{Q_3}$ maximally entangled states,
$\phi_1=\phi_2=45^{\circ}$ and  $\chi$ is arbitrary.
In case (I), the distribution is constrained by the symmetries given below:
\begin{subequations}
\begin{align}
  p(a_+,b_+,c_+) &= p(a_-,b_+,c_-), \label{eq:sym1}\\
  p(a_+,b_+,c_-) &= p(a_-,b_+,c_+), \label{eq:sym2}\\
  p(a_+,b_-,c_+) &= p(a_-,b_-,c_-). \label{eq:sym3}
\end{align}
\end{subequations}

In contrast, in case (II) the observe symmetry in  Eq.~\eqref{eq:sym3} is broken as
$p(a_+,b_-,c_+)-p(a_-,b_-,c_-)=\tfrac12\cos 2\phi$.
Rotating Charlie's measurement in case (III) breaks all three symmetries in
Eqs.~\eqref{eq:sym1}--\eqref{eq:sym3}. Nonetheless, a single
witness in Eq.~\eqref{eq:7} detects nonclassicality in all three cases as in Fig~\ref{fig:2}, demonstrating that it is
not tailored for any particular symmetric subspace. A more detailed analysis is given below.

\textbf{Case I: } Here, both sources emit identical states, i.e., $\phi_{1}=\phi_{2}=\phi$, and Alice and Charlie select the same measurement settings, i.e., $\chi=0^{\circ}$. In this case, from Eq.~\eqref{eq:7}, we obtain
\begin{equation}\label{eq:16}
\begin{split}
\mathcal{W}_{Q_{1}}={}&\cos^8\phi\,\sin^4\theta
+\sin^4\phi\left(\sin^4\phi+\cos^4\phi\right)\sin^2\theta\\
&+\tfrac12\left(\left|\cos2\phi\right|-\cos2\phi\right)\left(\cos\theta\,\sin^2\phi+\cos^2\phi\,\sin\theta\right)^2\\
&-\sin^6\phi\,\cos^2\phi\,\sin2\theta
\end{split}
\end{equation}
In Fig.~\ref{fig:2a}, we plot the functionals $\mathcal{W}_{Q_{1}}$ and $\mathcal{W}_{Q_{1}}^{\prime}$, where $\mathcal{W}_{Q_{1}}^{\prime}$ is obtained from $\mathcal{W}_{Q_{1}}$ by exchanging $a \leftrightarrow c$. For the quantum distribution, this swap corresponds to the transformations $\theta \rightarrow 90^{\circ}-\theta$ and $\phi \rightarrow 90^{\circ}-\phi$. The region in which both $\mathcal{W}_{Q_{1}}$ and $\mathcal{W}_{Q_{1}}^{\prime}$ are negative is shaded, marking the UC nonclassical regime. Specifically, when $\theta\leq 45^{\circ}$, UC nonclassicality is detected by $\mathcal{W}_{Q_{1}}< 0$, whereas for $\theta\geq 45^{\circ}$ it is indicated by $\mathcal{W}_{Q_{1}}^{\prime} < 0$. The contours $\mathcal{W}_{Q_{1}}=0$ and $\mathcal{W}_{Q_{1}}^{\prime}=0$ define the boundary separating classical from nonclassical regions.

\textbf{Case II: }
Here, $S_1$ produces the maximally entangled state $\ket{\psi_{45^{\circ}}}_{AB_{1}}=\frac{\ket{01}+\ket{10}}{\sqrt{2}}$, whereas $S_2$ generates a state that depends on $\phi$, namely $\ket{\psi_{\phi}}_{B_{2}C}=\sin\phi\ket{01}+\cos\phi\ket{10}$. Also Charlie select measurement state as $\chi =0^{\circ}$. All other steps of the protocol remain the same as in the previous case. The results are presented in Fig.~\ref{fig:2b}.
\begin{table*}[t]
\caption{Critical $v$ and $u$ values for specific angle parameters. For each case $\chi=0$.}
\label{tab:1}
{\renewcommand{\arraystretch}{1.25}%
\centering
\noindent\rule{\linewidth}{0.4pt}
\begin{tabular*}{\linewidth}{@{\extracolsep{\fill}}@{}cccccccc@{}}
\multicolumn{2}{c}{$\phi_{1}=\phi_{2}=\frac{67\pi}{360},\ \theta=\frac{7\pi}{120}$} &
\multicolumn{2}{c}{$\phi_{1}=\phi_{2}=\frac{19\pi}{90},\ \theta=\frac{7\pi}{90}$} &
\multicolumn{2}{c}{$\phi_{1}=\frac{\pi}{4},\ \phi_{2}=\frac{7\pi}{45},\ \theta=\frac{\pi}{15}$} &
\multicolumn{2}{c}{$\phi_{1}=\phi_{2}=\frac{\pi}{4},\ \theta=\arctan\!\left(\frac{1}{\pi}\right)$} \\
\hline
$v$ & $u$ & $v$ & $u$ & $v$ & $u$ & $v$ & $u$ \\
\hline
0.926 & 1.000 & 0.933 & 1.000 & 0.935 & 1.000 & 0.977 & 1.000 \\
1.000 & 0.889 & 1.000 & 0.825 & 1.000 & 0.854 & 1.000 & 0.745 \\
0.955 & 0.955 & 0.951 & 0.951 & 0.955 & 0.955 & 0.980 & 0.980 \\
\end{tabular*}
\noindent\rule{\linewidth}{0.4pt}}
\end{table*}

There are two simple things to notice about this quantum distribution. First, for certain values of $\phi$ that did not cause any violation in Case~I now violate the witness. Second, nonclassical effects are still visible even when $S_2$ produces a state with only a minimal degree of entanglement $\phi = 0.1^{\circ}$ and Bob performs a projective measurement with $\theta = 0.01^{\circ}$. However, if either contains no entanglement, then no violation occurs, even if $S_1$ provides a maximally entangled state.

\textbf{Case III: } In this case, both sources prepare maximally entangled states, while Alice and Charlie use asymmetric measurements, as $\chi$ is free. The results are shown in Fig.~\ref{fig:3a}. We observe that measurement asymmetry reduces the nonclassical region in this scenario and hence does not provide any added advantage.

\section{Robustness}
All experiments are affected by noise. To show nonclassical behavior under realistic, practical conditions, it is essential to take noise into consideration, since nonclassicality is meaningful only if it survives in noisy scenarios. To  analyze the robustness of our witness against noise, we model how noise affects the quantum states and the entangled measurement, and then examine upto what extent the nonclassical effect sustains.

To address this, we use a common and practical noise model as used in practical experiment \cite{xiao2026observationquantumnonclassicalityfreedom}. The sources emit states with isotropic noise $v$, so that
\begin{equation}\label{eq:17}
    \rho_{AB_{1}} = \rho_{B_{2}C} = v \ket{\psi_{\phi}}\bra{\psi_{\phi}} + (1-v)\frac{\mathbf{I}}{4}.
\end{equation}
For the central party Bob, we use the noise model for an imperfect Bell-state measurement. In particular, we consider,
\begin{equation}\label{eq:18}
\begin{aligned}
   E_{b = +1}^{u} = \Big(\frac{1+u}{2}\Big)\ket{\psi_{\theta}} \bra{\psi_{\theta}} +  \Big(\frac{1-u}{2}\Big)\ket{\psi_{\theta}}^{\perp}\bra{\psi_{\theta}}^{\perp}
\end{aligned}
\end{equation}
where $\ket{\psi_{\theta}}^{\perp} = \cos\theta\ket{01}-\sin\theta\ket{10}$. The device reads the correct  outcome $b=+1$ with probability $\Big(\frac{1+u}{2}\Big)$, and incorrectly reads the noisy state as a success with probability $\Big(\frac{1-u}{2}\Big)$. The complementary positive operator valued-measure element is then $E_{b=-1}^{u}=\mathbf{I}-E_{b=+1}^{u}$.

We assess the robustness of the witness in Eq.~\eqref{eq:7} in three scenarios: (i) noisy source states (critical visibility $v_{c}$) with an ideal measurement , (ii) a noisy entangled measurement (critical parameter $u_{c}$) with ideal states, and (iii) equal noise affecting both states and measurement ($u_c=v_c$). For each case we provide the angles $\theta$, $\phi$, and $\chi$ that yield critical noise parameters within $10^{-4}$ of the optimal thresholds. For scenario (i), the best threshold is $v_{c}\approx 0.926$, achieved at $\chi=0$, $\theta=\frac{7\pi}{120}$, and $\phi_{1}=\phi_{2}=\phi=\frac{67\pi}{360}$. For scenario (ii), we obtain $u_{c}=0.745$ using maximally entangled states, $\theta=\arctan\!\left(\frac{1}{\pi}\right)$ and $\chi=0$. For scenario (iii), the best equal-noise point $u_c=v_c=0.951$ is reached for $\chi=0$, $\theta=\frac{7\pi}{90}$, and $\phi_{1}=\phi_{2}=\phi=\frac{19\pi}{90}$. The optimal critical values obtained for each case examined for quantum distributions are summarized in Table~\ref{tab:1}.

\section{A connection to Supply-Demand Theorem for bipartite graphs} In an interesting observation we identify the classical causal model in Eq.~\eqref{eq:4} admits a natural reformulation as a feasibility problem on a complete bipartite graph. Consequently, the question of whether a given distribution is UC-classical reduces to a standard supply-demand problem. We prove that the supply-demand theorem\cite{Gale1957} for bipartite graphs fully characterize the UC-classicality. This is captured  in the  following theorem,
\begin{theorem}
The supply-demand theorem for a complete bipartite graph yields  the necessary and sufficient conditions for UC-classicality.
\end{theorem}
\begin{proof}[Sketch of the proof]
The full proof is lengthy and here we only sketch the main ideas. We first take Alice’s and Charlie’s response functions to be deterministic, which partitions the hidden-variable spaces of $\alpha$ and $\beta$ into four disjoint blocks each, while keeping Bob’s response function stochastic. We then interpret the observed probabilities $p(a,b,c)$ as demands and the block probabilities $\bigl(p(\alpha_i)\bigr)_{i=1}^4$ and $\bigl(p(\beta_j)\bigr)_{j=1}^4$ as supplies, giving a classical supply--demand problem on a complete bipartite graph. We prove that the supply-demand theorem for bipartite graphs allows us to completely eliminate Bob's response function, reducing the problem to only six free variables instead of sixty-three variables in deterministic model. We show that only fifteen  symmetric class of inequalities which are functions of six variables determines the necessity and sufficiency of UC-classicality. A detailed proof is deferred to the Appendix~\ref{app:C}.
\end{proof}
We remark here that the framework of supply-demand theorem illustrated here should have a broader implications. This may  open up new ways to tackle the challenging problem of characterizing classical correlations in other no-input network scenarios, such as, triangle network.

\section{Comparison to previous work of Landau et al. ~\cite{Lauand2025}} They proposed two classes of witnesses - the  observational and observational-interventional. Their first observational witness $\mathcal{I}$ is numerically derived in a constrained sub-space of the classical probability space, which is not experimentally testable. Another observational witness $\mathcal{I}'$ is derived without the sub-space constraint by invoking penalty functions, but the noise tolerance is very poor, $v_c=0.983$.  However, we find that the reported classical bound $\mathcal{I}'\leq 2.562$ is incorrect. The correct classical bound is $\mathcal{I}'\leq 2.603$ which further shrinks the nonclassical region (see Fig.~\ref{fig:3}). In fact, we provide a classical strategy for $\mathcal{I}'= 2.603$ in Appendix~\ref{app:D}.  

\begin{figure}[!t]
    \centering
        \centering
        \includegraphics[height=65mm, width=70mm,scale=1.5]{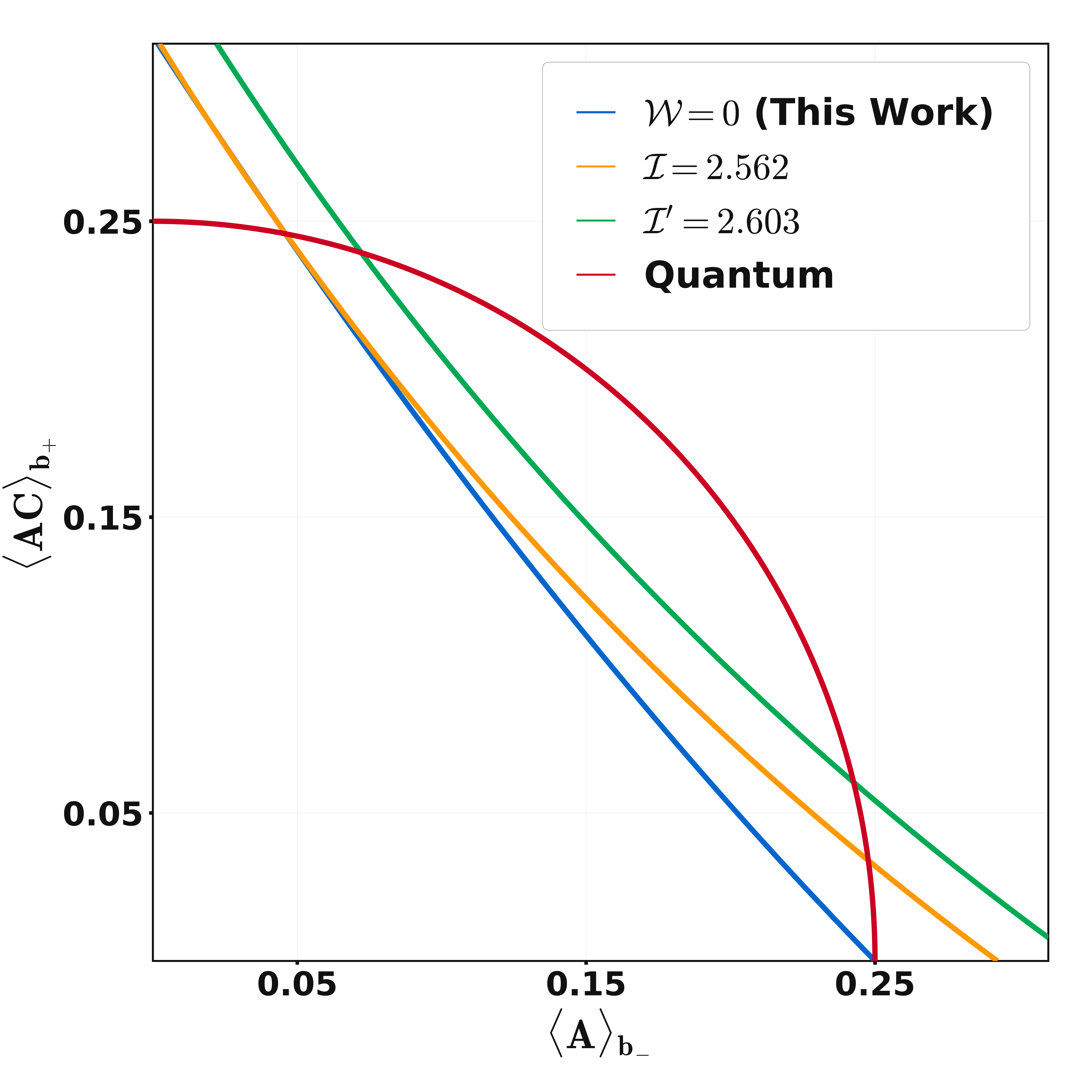}
\caption{ A correlator-space comparison noiseless case: \(p(a,b,c)= \frac{1}{8}\big[1 + b\langle B \rangle +2a\langle A \rangle_{b}+2c\langle C \rangle_{b}+2ac\langle AC \rangle_{b}\big]\), where \(\langle AC \rangle_{b} = \sum_{a, c \in \{+1, -1\}} ac\, p(a,b,c)\); the other correlators are obtained in the same way. We analyze the quantum distribution in \cite{Lauand2025}, comparing witnesses \(\mathcal{I}\) and \(\mathcal{I'}\) with the causal witness \(\mathcal{W}\) in Eq.~\eqref{eq:7}. While \(\mathcal{I}\) and \(\mathcal{I}'\) miss part of the nonclassical region, \(\mathcal{W}\) detects it correctly.}
    \label{fig:3}
\end{figure}
Next, we compare the nonclassical regions captured by  $\mathcal{I}$ and $\mathcal{I}'$ with our witness $\mathcal{W}$ in Eq.~\eqref{eq:7} in the noiseless case. The comparison in correlator space shown in Fig.~\ref{fig:3} illustrates that our witness detects a larger non-classical region. For maximally entangled states ($\phi_{1}=\phi_{2}=45^{\circ}$), the witnesses $\mathcal{I}$ and $\mathcal{I}'$ capture nonclassicality over a different range of $\theta$. But even their union fails to capture the entire nonclassical region. For instance, $\mathcal{I}$ and $\mathcal{I}'$ captures the nonclassicality in the interval $\theta\in (3.90^{\circ}, 39.70^{\circ})$ and $\theta\in(6.99^{\circ}, 36.61^{\circ})$, respectively.  In comparison, we show that $\mathcal{W}$ certifies nonclassicality for $\theta\in(0^{\circ},39.71^{\circ})$. In addition, we provide classical strategies at $\theta=0^{\circ}$ and $\theta=[39.71^{\circ},45^{\circ}]$(see Appendix~\ref{app:D}). Thus, our witness $\mathcal{W}$ in Eq.~\eqref{eq:7} covers the full nonclassical region which is tight on the classical boundary, and therefore serves as a necessary and sufficient condition that fully characterizes this family of distributions for the chosen measurement settings.

Now, in their noise model for Bob's measurement they consider  $\ket{\psi^-_{\theta}}=\sin\theta\ket{01}-\cos\theta\ket{10}$ which is not orthogonal to  $\ket{\psi^+_{\theta}}$ in Eq.~\eqref{eq:11}. With this unphysical noise model, they derived that the critical noise parameter for measurement is $u_{c}=0.534$. By adopting the correct noise model (as used in experiment \cite{xiao2026observationquantumnonclassicalityfreedom}) by taking $\ket{\psi^{-}_{\theta}}=\cos\theta\ket{01}-\sin\theta\ket{10}$ we derived the revised $u_{c}=0.834$ for their witness $\mathcal{I}'$ . In contrast, for our witness $\mathcal{W}$ the critical noise parameter is $u_{c}=0.745$, as shown in Table~\ref{tab:1}.

\section{Summary and Discussions} In sum, we provide a non-trivial characterization of  classical correlation set in minimal no-input casual network referred to as the UC scenario. For emperically testing the non-classicality, we  introduce a novel causal witness whose classical lower bound is derived by using a fully analytical approach. The witness separates classical from non-classical correlations for a family of quantum distributions. We analyze its  noise threshold and show that it is within the achievable limit of existing experimental technology. This then demonstrates the noise robust non-classicality in minimal no-input network without allowing any intervention, a feature which has not been hitherto demonstrated. Finally, we introduce a broader framework of characterizing non-classicality through the supply-demand theorem for bipartite graphs that enables to establish the necessary and sufficient conditions for UC-classicality.

There are several open problems following our work. The nonclassicality demonstrated here by considering Bob's measurement to be entangled basis. A recent work\cite{Polino2026} showed that separable measurement is sufficient to demonstrate the full-network-nonlocality in a standard bilocal scenario. It is thus an interesting open question whether Bob's separable measurement can reveal nonclassicality in the no-input UC scenario. We further note that in a no-input triangle network, the classical set of correlations is not fully characterized. We conjecture that the broader framework of supply-demand theorem developed here can be a useful tool for a complete characterization of classicality. Also, in  minimal triangle network, only a logical proof of nonclassicality is proved\cite{Don2026}, and no noise robust witness is derived. Our analytical derivation of the noise-robust witness can provide a strong motivation for deriving such a witness in no-input network scenarios. 

\section*{Acknowledgments}
We thank Rajat Pandey for many fruitful discussions. P.P. acknowledges funding from the University Grants Commission, Government of India, through a Ph.D. Fellowship (Beneficiary Code: BWBME00549175U). A.K.P. acknowledges the support from the Research Grant SERB/CRG/2021/004258, Government of India.
\bibliography{ref}
\newpage
\onecolumngrid
\appendix

\section{Construction of the general deterministic classical model}\label{A}
We present an explicit construction of the general deterministic classical model. In the UC scenario, the classical causal structure is described by
\begin{equation}\label{eqA:1}
 p(a,b,c)= \sum_{\alpha,\beta} p(\alpha)\,p(\beta)\,p(a\mid b,\alpha)\,p(b\mid\alpha,\beta)\,p(c\mid b,\beta).
\end{equation}
Equivalently, by rearranging the grouping of terms slightly, we can express Eq.~\eqref{eqA:1} as
\begin{equation}
 p(a,b,c)= \sum_{\alpha} p(\alpha)\,p(a\mid b,\alpha)
 \sum_{\beta} p(\beta)\,p(b\mid\alpha,\beta)\,p(c\mid b,\beta).
\end{equation}
Note that Alice's response function  $p(a\mid b,\alpha)$ depends only on the hidden variable $\alpha$ and Bob's outcome $b$. Since each party has binary outcomes, the state space $\Lambda_\alpha$ of $\alpha$ is partitioned into two parts for each fixed value of $b$. Building on this, we introduce the following definition:
\begin{definition}
We define the sets
\begin{equation}\label{eqA:2}
\begin{aligned}
\alpha_{00} &= \{\alpha : p(a_{+} \mid b_{+},\alpha)=1\}, & \alpha_{01} &= \{\alpha : p(a_{-} \mid b_{+},\alpha)=1\}, \\
\alpha_{10} &= \{\alpha : p(a_{+} \mid b_{-},\alpha)=1\}, & \alpha_{11} &= \{\alpha : p(a_{-} \mid b_{-},\alpha)=1\}.
\end{aligned}
\end{equation}
This yields a partition of $\Lambda_\alpha$ corresponding to Alice's deterministic response functions.
\end{definition}

Note that Eq.~\eqref{eqA:2} directly implies:
\begin{equation}\label{eqA:3}
    \begin{aligned}
        \alpha_{00} \cap \alpha_{01} = \emptyset, &\qquad
        \alpha_{10} \cap \alpha_{11} = \emptyset, &\qquad
        \alpha_{00} \cup \alpha_{01}=\alpha_{10} \cup \alpha_{11}=\Lambda_\alpha
    \end{aligned}
\end{equation}
\begin{center}
\begin{tikzpicture}[scale=0.75, transform shape]
  
  \draw[rounded corners=8pt, fill=violet!15, draw=violet, line width=1pt] 
    (0, 0) rectangle (3, 3);
  \node at (1.5, 1.5) {\Large $\Lambda_\alpha$};
  
  \draw[rounded corners=8pt, fill=violet!15, draw=violet, line width=1pt] 
    (4.5, 0) rectangle (7.5, 3);
  \draw[violet, line width=1pt] (4.5, 1.5) -- (7.5, 1.5);
  \node at (6, 0.75) {\Large $\alpha_{01}$};
  \node at (6, 2.25) {\Large $\alpha_{00}$};
  
  \draw[rounded corners=8pt, fill=violet!15, draw=violet, line width=1pt] 
    (9, 0) rectangle (12, 3);
  \draw[violet, line width=1pt] (10.5, 0) -- (10.5, 3);
  \node at (9.75, 1.5) {\Large $\alpha_{10}$};
  \node at (11.25, 1.5) {\Large $\alpha_{11}$};
  
\end{tikzpicture}
\end{center}

On the other hand, in general:
\begin{equation}\label{eqA:4}
    \begin{aligned}
        \alpha_{00} \cap \alpha_{10} \neq \emptyset, &\qquad
        \alpha_{00} \cap \alpha_{11} \neq \emptyset, &\qquad
        \alpha_{01} \cap \alpha_{10} \neq \emptyset, &\qquad
        \alpha_{01} \cap \alpha_{11} \neq \emptyset.
    \end{aligned}
\end{equation}
\begin{center}
\begin{tikzpicture}[scale=0.75, transform shape]

 \draw[rounded corners=6pt, fill=violet!15, draw=violet, line width=1pt] 
    (0, 0) rectangle (4, 3);
  \node at (2, 1.5) {\Large $\Lambda_\alpha$};

  \draw[->, line width=1.5pt] (5,1.5) -- (7,1.5);

  \draw[rounded corners=6pt, fill=violet!15, draw=violet, line width=1pt]
    (8,0) rectangle (12,3);
  \draw[violet, line width=1pt] (10,0) -- (10,3);
  \draw[violet, line width=1pt] (8,1.5) -- (12,1.5);

  \node at (9,2.25) {\large $\alpha_{00}\cap\alpha_{10}$};
  \node at (11,2.25) {\large $\alpha_{00}\cap\alpha_{11}$};
  \node at (9,0.75) {\large $\alpha_{01}\cap\alpha_{10}$};
  \node at (11,0.75) {\large $\alpha_{01}\cap\alpha_{11}$};

\end{tikzpicture}
\end{center}

Thus, each subset $\alpha_{ij}$ can be written as a union of mutually exclusive sets. We obtain:
\begin{equation}\label{eqA:5}
    \begin{aligned}
        \alpha_{00} =  (\alpha_{00} \cap \alpha_{10}) \cup  (\alpha_{00} \cap \alpha_{11}), &\qquad
        \alpha_{01} =  (\alpha_{01} \cap \alpha_{10}) \cup  (\alpha_{01} \cap \alpha_{11})\\
        \alpha_{10} =  (\alpha_{00} \cap \alpha_{10}) \cup  (\alpha_{01} \cap \alpha_{10}), &\qquad
        \alpha_{11} =  (\alpha_{00} \cap \alpha_{11}) \cup  (\alpha_{01} \cap \alpha_{11})
    \end{aligned}
\end{equation}
To simplify, let us define:
\begin{equation}\label{eqA:6}
    \begin{aligned}
        \alpha_{1} = \alpha_{00} \cap \alpha_{10}, &\qquad
        \alpha_{2} = \alpha_{00} \cap \alpha_{11}, &\qquad
        \alpha_{3} = \alpha_{01} \cap \alpha_{10}, &\qquad
        \alpha_{4} = \alpha_{01} \cap \alpha_{11}.
    \end{aligned}
\end{equation}
Eq.~\eqref{eqA:5} can be written as follows:
\begin{equation}\label{eqA:7}
    \begin{aligned}
        \alpha_{00} =  \alpha_{1} \cup \alpha_{2}, &\qquad
        \alpha_{01} =  \alpha_{3} \cup \alpha_{4}\\
        \alpha_{10} =  \alpha_{1} \cup \alpha_{3}, &\qquad
        \alpha_{11} =  \alpha_{2} \cup \alpha_{4}.
    \end{aligned}
\end{equation}
Using the fact that if two sets $A$ and $B$ are disjoint, then $p(A\cap B)=0$, we have $p(A\cup B)=p(A)+p(B)$. Hence,

\begin{equation}\label{eqA:8}
    \begin{aligned}
        p(\alpha_{00})= p(\alpha_{1})+p(\alpha_{2}), &\qquad
        p(\alpha_{01})= p(\alpha_{3})+p(\alpha_{4}), &\qquad
        p(\alpha_{10})= p(\alpha_{1})+p(\alpha_{3}), &\qquad
        p(\alpha_{11})= p(\alpha_{2})+p(\alpha_{4})
    \end{aligned}
\end{equation}
With this, the general distribution can be written as,

\begin{subequations}\label{eqA:9}
\begin{align}
p(a_{+},b_{+},c_{+}) 
&=
\sum_{\alpha_1} p(\alpha_1)
\sum_{\beta} p(\beta)\,
p(b_{+}|\alpha_1,\beta)\,
p(c_{+}|b_{+},\beta)
\quad+
\sum_{\alpha_2} p(\alpha_2)
\sum_{\beta} p(\beta)\,
p(b_{+}|\alpha_2,\beta)\,
p(c_{+}|b_{+},\beta),
\\[1em]
p(a_{+},b_{+},c_{-})
&=
\sum_{\alpha_1} p(\alpha_1)
\sum_{\beta} p(\beta)\,
p(b_{+}|\alpha_1,\beta)\,
p(c_{-}|b_{+},\beta)
\quad+
\sum_{\alpha_2} p(\alpha_2)
\sum_{\beta} p(\beta)\,
p(b_{+}|\alpha_2,\beta)\,
p(c_{-}|b_{+},\beta),
\\[1em]
p(a_{-},b_{+},c_{+})
&=
\sum_{\alpha_3} p(\alpha_3)
\sum_{\beta} p(\beta)\,
p(b_{+}|\alpha_3,\beta)\,
p(c_{+}|b_{+},\beta)
\quad+
\sum_{\alpha_4} p(\alpha_4)
\sum_{\beta} p(\beta)\,
p(b_{+}|\alpha_4,\beta)\,
p(c_{+}|b_{+},\beta),
\\[1em]
p(a_{-},b_{+},c_{-})
&=
\sum_{\alpha_3} p(\alpha_3)
\sum_{\beta} p(\beta)\,
p(b_{+}|\alpha_3,\beta)\,
p(c_{-}|b_{+},\beta)
\quad+
\sum_{\alpha_4} p(\alpha_4)
\sum_{\beta} p(\beta)\,
p(b_{+}|\alpha_4,\beta)\,
p(c_{-}|b_{+},\beta),
\\[1em]
p(a_{+},b_{-},c_{+})
&=
\sum_{\alpha_1} p(\alpha_1)
\sum_{\beta} p(\beta)\,
p(b_{-}|\alpha_1,\beta)\,
p(c_{+}|b_{-},\beta)
\quad+
\sum_{\alpha_3} p(\alpha_3)
\sum_{\beta} p(\beta)\,
p(b_{-}|\alpha_3,\beta)\,
p(c_{+}|b_{-},\beta),
\\[1em]
p(a_{+},b_{-},c_{-})
&=
\sum_{\alpha_1} p(\alpha_1)
\sum_{\beta} p(\beta)\,
p(b_{-}|\alpha_1,\beta)\,
p(c_{-}|b_{-},\beta)
\quad+
\sum_{\alpha_3} p(\alpha_3)
\sum_{\beta} p(\beta)\,
p(b_{-}|\alpha_3,\beta)\,
p(c_{-}|b_{-},\beta),
\\[1em]
p(a_{-},b_{-},c_{+})
&=
\sum_{\alpha_2} p(\alpha_2)
\sum_{\beta} p(\beta)\,
p(b_{-}|\alpha_2,\beta)\,
p(c_{+}|b_{-},\beta)
\quad+
\sum_{\alpha_4} p(\alpha_4)
\sum_{\beta} p(\beta)\,
p(b_{-}|\alpha_4,\beta)\,
p(c_{+}|b_{-},\beta),
\\[1em]
p(a_{-},b_{-},c_{-})
&=
\sum_{\alpha_2} p(\alpha_2)
\sum_{\beta} p(\beta)\,
p(b_{-}|\alpha_2,\beta)\,
p(c_{-}|b_{-},\beta)
\quad+
\sum_{\alpha_4} p(\alpha_4)
\sum_{\beta} p(\beta)\,
p(b_{-}|\alpha_4,\beta)\,
p(c_{-}|b_{-},\beta).
\end{align}
\end{subequations}

Given $\beta$ and a subset of $\alpha$, the variable $b$ is binary valued, and for a given $\beta$ and $b$, the variable $c$ is also binary valued. Therefore, for each subset of $\alpha$, we define:

\begin{definition}
Given $\alpha_{1}$, we define the following sets,
\begin{equation}\label{eqA:10}
    \begin{aligned}
        \beta_{1,0} &= \{\beta : p(b_{+}|\alpha_{1},\beta) = 1,\; p(c_{+}|b_{+},\beta) = 1\}, &\qquad
        \beta_{1,1} &= \{\beta : p(b_{+}|\alpha_{1},\beta) = 1,\; p(c_{-}|b_{+},\beta) = 1\}\\
       \beta_{1,2} &= \{\beta : p(b_{-}|\alpha_{1},\beta) = 1,\; p(c_{+}|b_{-},\beta) = 1\}, &\qquad
       \beta_{1,3} &= \{\beta : p(b_{-}|\alpha_{1},\beta) = 1,\; p(c_{-}|b_{-},\beta) = 1\}
    \end{aligned}
\end{equation}
This forms a partition of $\Lambda_\beta$ for given $\alpha_{1}$.
\end{definition}

\begin{definition}
Given $\alpha_{2}$, we define the following sets:
\begin{equation}\label{eqA:11}
    \begin{aligned}
        \beta_{2,0} &= \{\beta : p(b_{+}|\alpha_{2},\beta) = 1,\; p(c_{+}|b_{+},\beta) = 1\}, &\qquad
        \beta_{2,1} &= \{\beta : p(b_{+}|\alpha_{2},\beta) = 1,\; p(c_{-}|b_{+},\beta) = 1\}\\
        \beta_{2,2} &= \{\beta : p(b_{-}|\alpha_{2},\beta) = 1,\; p(c_{+}|b_{-},\beta) = 1\}, &\qquad
        \beta_{2,3} &= \{\beta : p(b_{-}|\alpha_{2},\beta) = 1,\; p(c_{-}|b_{-},\beta) = 1\}
    \end{aligned}
\end{equation}
This forms a partition of $\Lambda_\beta$ for a given $\alpha_{2}$.
\end{definition}

\begin{definition}
Given $\alpha_{3}$, we define the following sets:
\begin{equation}\label{eqA:12}
    \begin{aligned}
        \beta_{3,0} &= \{\beta : p(b_{+}|\alpha_{3},\beta) = 1,\; p(c_{+}|b_{+},\beta) = 1\}, &\qquad
        \beta_{3,1} &= \{\beta : p(b_{+}|\alpha_{3},\beta) = 1,\; p(c_{-}|b_{+},\beta) = 1\}\\
       \beta_{3,2} &= \{\beta : p(b_{-}|\alpha_{3},\beta) = 1,\; p(c_{+}|b_{-},\beta) = 1\}, &\qquad
       \beta_{3,3} &= \{\beta : p(b_{-}|\alpha_{3},\beta) = 1,\; p(c_{-}|b_{-},\beta) = 1\}
    \end{aligned}
\end{equation}

This forms a partition of $\Lambda_\beta$ for given $\alpha_{3}$.
\end{definition}

\begin{definition}
Given $\alpha_{4}$, we define the following sets:
\begin{equation}\label{eqA:13}
    \begin{aligned}
        \beta_{4,0} &= \{\beta : p(b_{+}|\alpha_{4},\beta) = 1,\; p(c_{+}|b_{+},\beta) = 1\}, &\qquad
        \beta_{4,1} &= \{\beta : p(b_{+}|\alpha_{4},\beta) = 1,\; p(c_{-}|b_{+},\beta) = 1\}\\
       \beta_{4,2} &= \{\beta : p(b_{-}|\alpha_{4},\beta) = 1,\; p(c_{+}|b_{-},\beta) = 1\}, &\qquad
       \beta_{4,3} &= \{\beta : p(b_{-}|\alpha_{4},\beta) = 1,\; p(c_{-}|b_{-},\beta) = 1\}
    \end{aligned}
\end{equation}
This forms a partition of $\Lambda_\beta$ for given $\alpha_{4}$.
\end{definition}

Note that Eqs.~\eqref{eqA:10}--\eqref{eqA:13} directly imply that:

\begin{equation}\label{eqA:14}
    \begin{aligned}
        \beta_{1,i} \cap \beta_{1,j} &= \emptyset, &\qquad
        \beta_{2,i} \cap \beta_{2,j} &= \emptyset, &\qquad
        \beta_{3,i} \cap \beta_{3,j} &= \emptyset, &\qquad
        \beta_{4,i} \cap \beta_{4,j} &= \emptyset \qquad \forall \; i\neq j.
    \end{aligned}
\end{equation}
\begin{center}
\begin{tikzpicture}[scale=0.75, transform shape]

\node at (2,3.4) {\Large $\alpha_1$};
\draw[rounded corners=6pt, fill=violet!15, draw=violet, line width=1pt]
  (0,0) rectangle (4,2.5);
\draw[violet, line width=1pt] (2,0) -- (2,2.5);
\draw[violet, line width=1pt] (0,1.25) -- (4,1.25);

\node at (1,1.9) {\large $\beta_{1,0}$};
\node at (3,1.9) {\large $\beta_{1,1}$};
\node at (1,0.6) {\large $\beta_{1,2}$};
\node at (3,0.6) {\large $\beta_{1,3}$};

\node at (8,3.4) {\Large $\alpha_2$};
\draw[rounded corners=6pt, fill=violet!15, draw=violet, line width=1pt]
  (6,0) rectangle (10,2.5);
\draw[violet, line width=1pt] (8,0) -- (8,2.5);
\draw[violet, line width=1pt] (6,1.25) -- (10,1.25);

\node at (7,1.9) {\large $\beta_{2,0}$};
\node at (9,1.9) {\large $\beta_{2,1}$};
\node at (7,0.6) {\large $\beta_{2,2}$};
\node at (9,0.6) {\large $\beta_{2,3}$};

\node at (14,3.4) {\Large $\alpha_3$};
\draw[rounded corners=6pt, fill=violet!15, draw=violet, line width=1pt]
  (12,0) rectangle (16,2.5);
\draw[violet, line width=1pt] (14,0) -- (14,2.5);
\draw[violet, line width=1pt] (12,1.25) -- (16,1.25);

\node at (13,1.9) {\large $\beta_{3,0}$};
\node at (15,1.9) {\large $\beta_{3,1}$};
\node at (13,0.6) {\large $\beta_{3,2}$};
\node at (15,0.6) {\large $\beta_{3,3}$};

\node at (20,3.4) {\Large $\alpha_4$};
\draw[rounded corners=6pt, fill=violet!15, draw=violet, line width=1pt]
  (18,0) rectangle (22,2.5);
\draw[violet, line width=1pt] (20,0) -- (20,2.5);
\draw[violet, line width=1pt] (18,1.25) -- (22,1.25);

\node at (19,1.9) {\large $\beta_{4,0}$};
\node at (21,1.9) {\large $\beta_{4,1}$};
\node at (19,0.6) {\large $\beta_{4,2}$};
\node at (21,0.6) {\large $\beta_{4,3}$};

\end{tikzpicture}
\end{center}
For each subset of $\alpha$, the $\Lambda_\beta$ can be partitioned into four mutually exclusive sets. The subsets arising from different choices of $\alpha_{i}$ are generally incomparable. Relations between them can be determined only in certain cases,

\begin{equation}\label{eqA:15}
    \begin{aligned}
        \beta_{i,0} \cap \beta_{j,1} &= \emptyset, &\qquad
        \beta_{i,1} \cap \beta_{j,0} &= \emptyset, &\qquad
        \beta_{i,2} \cap \beta_{j,3} &= \emptyset, &\qquad
        \beta_{i,3} \cap \beta_{j,2} &= \emptyset \qquad \forall \; i,j.
    \end{aligned}
\end{equation}

The remaining sets need not be mutually exclusive. Following the same logic as in Eq.~\eqref{eqA:5}, we can write each $\beta_{i,j}$ as a union of 15 mutually exclusive subsets of $\Lambda_\beta$. In particular, we can write
\begin{align}
\beta_{1,0} \label{eqA:16}
={}&
(\beta_{1,0}\cap \beta_{2,0}\cap \beta_{3,0}\cap \beta_{4,0})
\;\cup\;
(\beta_{1,0}\cap \beta_{2,0}\cap \beta_{3,0}\cap \beta_{4,2})
\;\cup\;
(\beta_{1,0}\cap \beta_{2,0}\cap \beta_{3,0}\cap \beta_{4,3})
\nonumber\\[1mm]
&\cup\;
(\beta_{1,0}\cap \beta_{2,0}\cap \beta_{3,2}\cap \beta_{4,0})
\;\cup\;
(\beta_{1,0}\cap \beta_{2,0}\cap \beta_{3,2}\cap \beta_{4,2})
\;\cup\;
(\beta_{1,0}\cap \beta_{2,0}\cap \beta_{3,3}\cap \beta_{4,0})
\nonumber\\[1mm]
&\cup\;
(\beta_{1,0}\cap \beta_{2,0}\cap \beta_{3,3}\cap \beta_{4,3})
\;\cup\;
(\beta_{1,0}\cap \beta_{2,2}\cap \beta_{3,0}\cap \beta_{4,0})
\;\cup\;
(\beta_{1,0}\cap \beta_{2,2}\cap \beta_{3,0}\cap \beta_{4,2})
\nonumber\\[1mm]
&\cup\;
(\beta_{1,0}\cap \beta_{2,2}\cap \beta_{3,2}\cap \beta_{4,0})
\;\cup\;
(\beta_{1,0}\cap \beta_{2,2}\cap \beta_{3,2}\cap \beta_{4,2})
\;\cup\;
(\beta_{1,0}\cap \beta_{2,3}\cap \beta_{3,0}\cap \beta_{4,0})
\nonumber\\[1mm]
&\cup\;
(\beta_{1,0}\cap \beta_{2,3}\cap \beta_{3,0}\cap \beta_{4,3})
\;\cup\;
(\beta_{1,0}\cap \beta_{2,3}\cap \beta_{3,3}\cap \beta_{4,0})
\;\cup\;
(\beta_{1,0}\cap \beta_{2,3}\cap \beta_{3,3}\cap \beta_{4,3}).
\end{align}

\begin{align}
\beta_{1,1} \label{eqA:17}
={}&
(\beta_{1,1}\cap \beta_{2,1}\cap \beta_{3,1}\cap \beta_{4,1})
\cup
(\beta_{1,1}\cap \beta_{2,1}\cap \beta_{3,1}\cap \beta_{4,2})
\cup
(\beta_{1,1}\cap \beta_{2,1}\cap \beta_{3,1}\cap \beta_{4,3})
\nonumber\\[1mm]
&\cup
(\beta_{1,1}\cap \beta_{2,1}\cap \beta_{3,2}\cap \beta_{4,1})
\cup
(\beta_{1,1}\cap \beta_{2,1}\cap \beta_{3,2}\cap \beta_{4,2})
\cup
(\beta_{1,1}\cap \beta_{2,1}\cap \beta_{3,3}\cap \beta_{4,1})
\nonumber\\[1mm]
&\cup
(\beta_{1,1}\cap \beta_{2,1}\cap \beta_{3,3}\cap \beta_{4,3})
\cup
(\beta_{1,1}\cap \beta_{2,2}\cap \beta_{3,1}\cap \beta_{4,1})
\cup
(\beta_{1,1}\cap \beta_{2,2}\cap \beta_{3,1}\cap \beta_{4,2})
\nonumber\\[1mm]
&\cup
(\beta_{1,1}\cap \beta_{2,2}\cap \beta_{3,2}\cap \beta_{4,1})
\cup
(\beta_{1,1}\cap \beta_{2,2}\cap \beta_{3,2}\cap \beta_{4,2})
\cup
(\beta_{1,1}\cap \beta_{2,3}\cap \beta_{3,1}\cap \beta_{4,1})
\nonumber\\[1mm]
&\cup
(\beta_{1,1}\cap \beta_{2,3}\cap \beta_{3,1}\cap \beta_{4,3})
\cup
(\beta_{1,1}\cap \beta_{2,3}\cap \beta_{3,3}\cap \beta_{4,1})
\cup
(\beta_{1,1}\cap \beta_{2,3}\cap \beta_{3,3}\cap \beta_{4,3}).
\end{align}

\begin{align}
\beta_{1,2} \label{eqA:18}
&=
(\beta_{1,2}\cap\beta_{2,0}\cap\beta_{3,0}\cap\beta_{4,0})
\cup
(\beta_{1,2}\cap\beta_{2,0}\cap\beta_{3,0}\cap\beta_{4,2})
\cup
(\beta_{1,2}\cap\beta_{2,0}\cap\beta_{3,2}\cap\beta_{4,0})
\nonumber\\[1mm]
&\quad\cup
(\beta_{1,2}\cap\beta_{2,0}\cap\beta_{3,2}\cap\beta_{4,2})
\cup
(\beta_{1,2}\cap\beta_{2,1}\cap\beta_{3,1}\cap\beta_{4,1})
\cup
(\beta_{1,2}\cap\beta_{2,1}\cap\beta_{3,1}\cap\beta_{4,2})
\nonumber\\[1mm]
&\quad\cup
(\beta_{1,2}\cap\beta_{2,1}\cap\beta_{3,2}\cap\beta_{4,1})
\cup
(\beta_{1,2}\cap\beta_{2,1}\cap\beta_{3,2}\cap\beta_{4,2})
\cup
(\beta_{1,2}\cap\beta_{2,2}\cap\beta_{3,0}\cap\beta_{4,0})
\nonumber\\[1mm]
&\quad\cup
(\beta_{1,2}\cap\beta_{2,2}\cap\beta_{3,0}\cap\beta_{4,2})
\cup
(\beta_{1,2}\cap\beta_{2,2}\cap\beta_{3,1}\cap\beta_{4,1})
\cup
(\beta_{1,2}\cap\beta_{2,2}\cap\beta_{3,1}\cap\beta_{4,2})
\nonumber\\[1mm]
&\quad\cup
(\beta_{1,2}\cap\beta_{2,2}\cap\beta_{3,2}\cap\beta_{4,0})
\cup
(\beta_{1,2}\cap\beta_{2,2}\cap\beta_{3,2}\cap\beta_{4,1})
\cup
(\beta_{1,2}\cap\beta_{2,2}\cap\beta_{3,2}\cap\beta_{4,2}).
\end{align}

\begin{align}
\beta_{1,3} \label{eqA:19}
&=
(\beta_{1,3}\cap\beta_{2,0}\cap\beta_{3,0}\cap\beta_{4,0})
\cup
(\beta_{1,3}\cap\beta_{2,0}\cap\beta_{3,0}\cap\beta_{4,3})
\cup
(\beta_{1,3}\cap\beta_{2,0}\cap\beta_{3,3}\cap\beta_{4,0})
\nonumber\\[1mm]
&\quad\cup
(\beta_{1,3}\cap\beta_{2,0}\cap\beta_{3,3}\cap\beta_{4,3})
\cup
(\beta_{1,3}\cap\beta_{2,1}\cap\beta_{3,1}\cap\beta_{4,1})
\cup
(\beta_{1,3}\cap\beta_{2,1}\cap\beta_{3,1}\cap\beta_{4,3})
\nonumber\\[1mm]
&\quad\cup
(\beta_{1,3}\cap\beta_{2,1}\cap\beta_{3,3}\cap\beta_{4,1})
\cup
(\beta_{1,3}\cap\beta_{2,1}\cap\beta_{3,3}\cap\beta_{4,3})
\cup
(\beta_{1,3}\cap\beta_{2,3}\cap\beta_{3,0}\cap\beta_{4,0})
\nonumber\\[1mm]
&\quad\cup
(\beta_{1,3}\cap\beta_{2,3}\cap\beta_{3,0}\cap\beta_{4,3})
\cup
(\beta_{1,3}\cap\beta_{2,3}\cap\beta_{3,1}\cap\beta_{4,1})
\cup
(\beta_{1,3}\cap\beta_{2,3}\cap\beta_{3,1}\cap\beta_{4,3})
\nonumber\\[1mm]
&\quad\cup
(\beta_{1,3}\cap\beta_{2,3}\cap\beta_{3,3}\cap\beta_{4,0})
\cup
(\beta_{1,3}\cap\beta_{2,3}\cap\beta_{3,3}\cap\beta_{4,1})
\cup
(\beta_{1,3}\cap\beta_{2,3}\cap\beta_{3,3}\cap\beta_{4,3}).
\end{align}

The $\Lambda_\beta$ can be expressed as a union of 60 mutually exclusive subsets. Consequently, the subsets of $\beta$ corresponding to each $\alpha_{i}$ can be represented as unions of combinations of these 60 fundamental subsets. Before proceeding further, we introduce a simplified notation.
\begin{equation}\label{eqA:20}
    \begin{aligned}
       \beta_1 &= \beta_{1,0} \cap \beta_{2,0} \cap \beta_{3,0} \cap \beta_{4,0}, & 
       \beta_2 &= \beta_{1,0} \cap \beta_{2,0} \cap \beta_{3,0} \cap \beta_{4,2}, & 
       \beta_3 &= \beta_{1,0} \cap \beta_{2,0} \cap \beta_{3,0} \cap \beta_{4,3}, & 
       \beta_4 &= \beta_{1,0} \cap \beta_{2,0} \cap \beta_{3,2} \cap \beta_{4,0} \\
       \beta_5 &= \beta_{1,0} \cap \beta_{2,0} \cap \beta_{3,2} \cap \beta_{4,2}, & 
       \beta_6 &= \beta_{1,0} \cap \beta_{2,0} \cap \beta_{3,3} \cap \beta_{4,0}, & 
       \beta_7 &= \beta_{1,0} \cap \beta_{2,1} \cap \beta_{3,3} \cap \beta_{4,3}, & 
       \beta_8 &= \beta_{1,0} \cap \beta_{2,2} \cap \beta_{3,0} \cap \beta_{4,0} \\
       \beta_9 &= \beta_{1,0} \cap \beta_{2,2} \cap \beta_{3,0} \cap \beta_{4,2}, & 
       \beta_{10} &= \beta_{1,0} \cap \beta_{2,2} \cap \beta_{3,2} \cap \beta_{4,0}, & 
       \beta_{11} &= \beta_{1,0} \cap \beta_{2,2} \cap \beta_{3,2} \cap \beta_{4,2}, & 
       \beta_{12} &= \beta_{1,0} \cap \beta_{2,3} \cap \beta_{3,0} \cap \beta_{4,0} \\
       \beta_{13} &= \beta_{1,0} \cap \beta_{2,3} \cap \beta_{3,0} \cap \beta_{4,3}, & 
       \beta_{14} &= \beta_{1,0} \cap \beta_{2,3} \cap \beta_{3,3} \cap \beta_{4,0}, & 
       \beta_{15} &= \beta_{1,0} \cap \beta_{2,3} \cap \beta_{3,3} \cap \beta_{4,3} 
    \end{aligned}
\end{equation}

\begin{equation}\label{eqA:21}
    \begin{aligned}
        \beta_{16} &= \beta_{1,1} \cap \beta_{2,1} \cap \beta_{3,1} \cap \beta_{4,1}, & 
        \beta_{17} &= \beta_{1,1} \cap \beta_{2,1} \cap \beta_{3,1} \cap \beta_{4,2}, & 
        \beta_{18} &= \beta_{1,1} \cap \beta_{2,1} \cap \beta_{3,1} \cap \beta_{4,3}, & 
        \beta_{19} &= \beta_{1,1} \cap \beta_{2,1} \cap \beta_{3,2} \cap \beta_{4,1} \\
        \beta_{20} &= \beta_{1,1} \cap \beta_{2,1} \cap \beta_{3,2} \cap \beta_{4,2}, & 
        \beta_{21} &= \beta_{1,1} \cap \beta_{2,1} \cap \beta_{3,3} \cap \beta_{4,1}, & 
        \beta_{22} &= \beta_{1,1} \cap \beta_{2,1} \cap \beta_{3,3} \cap \beta_{4,3}, & 
        \beta_{23} &= \beta_{1,1} \cap \beta_{2,2} \cap \beta_{3,1} \cap \beta_{4,1} \\
        \beta_{24} &= \beta_{1,1} \cap \beta_{2,2} \cap \beta_{3,1} \cap \beta_{4,2}, & 
        \beta_{25} &= \beta_{1,1} \cap \beta_{2,2} \cap \beta_{3,2} \cap \beta_{4,1}, & 
        \beta_{26} &= \beta_{1,1} \cap \beta_{2,2} \cap \beta_{3,2} \cap \beta_{4,2}, & 
        \beta_{27} &= \beta_{1,1} \cap \beta_{2,3} \cap \beta_{3,1} \cap \beta_{4,1} \\
        \beta_{28} &= \beta_{1,1} \cap \beta_{2,3} \cap \beta_{3,1} \cap \beta_{4,3}, & 
        \beta_{29} &= \beta_{1,1} \cap \beta_{2,3} \cap \beta_{3,3} \cap \beta_{4,1}, & 
        \beta_{30} &= \beta_{1,1} \cap \beta_{2,3} \cap \beta_{3,3} \cap \beta_{4,3}
    \end{aligned}
\end{equation}

\begin{equation}\label{eqA:22}
    \begin{aligned}
        \beta_{31} &= \beta_{1,2} \cap \beta_{2,0} \cap \beta_{3,0} \cap \beta_{4,0}, & 
        \beta_{32} &= \beta_{1,2} \cap \beta_{2,0} \cap \beta_{3,0} \cap \beta_{4,2}, & 
        \beta_{33} &= \beta_{1,2} \cap \beta_{2,0} \cap \beta_{3,2} \cap \beta_{4,0}, & 
        \beta_{34} &= \beta_{1,2} \cap \beta_{2,0} \cap \beta_{3,2} \cap \beta_{4,2} \\
        \beta_{35} &= \beta_{1,2} \cap \beta_{2,1} \cap \beta_{3,1} \cap \beta_{4,1}, & 
        \beta_{36} &= \beta_{1,2} \cap \beta_{2,1} \cap \beta_{3,1} \cap \beta_{4,2}, & 
        \beta_{37} &= \beta_{1,2} \cap \beta_{2,1} \cap \beta_{3,2} \cap \beta_{4,1}, & 
        \beta_{38} &= \beta_{1,2} \cap \beta_{2,1} \cap \beta_{3,2} \cap \beta_{4,2} \\
        \beta_{39} &= \beta_{1,2} \cap \beta_{2,2} \cap \beta_{3,0} \cap \beta_{4,0}, & 
        \beta_{40} &= \beta_{1,2} \cap \beta_{2,2} \cap \beta_{3,0} \cap \beta_{4,2}, & 
        \beta_{41} &= \beta_{1,2} \cap \beta_{2,2} \cap \beta_{3,1} \cap \beta_{4,1}, & 
        \beta_{42} &= \beta_{1,2} \cap \beta_{2,2} \cap \beta_{3,1} \cap \beta_{4,2} \\
        \beta_{43} &= \beta_{1,2} \cap \beta_{2,2} \cap \beta_{3,2} \cap \beta_{4,0}, & 
        \beta_{44} &= \beta_{1,2} \cap \beta_{2,2} \cap \beta_{3,2} \cap \beta_{4,1}, & 
        \beta_{45} &= \beta_{1,2} \cap \beta_{2,2} \cap \beta_{3,2} \cap \beta_{4,2}
    \end{aligned}
\end{equation}

\begin{equation}\label{eqA:23}
    \begin{aligned}
        \beta_{46} &= \beta_{1,3} \cap \beta_{2,0} \cap \beta_{3,0} \cap \beta_{4,0}, & 
        \beta_{47} &= \beta_{1,3} \cap \beta_{2,0} \cap \beta_{3,0} \cap \beta_{4,3}, & 
        \beta_{48} &= \beta_{1,3} \cap \beta_{2,0} \cap \beta_{3,3} \cap \beta_{4,0}, & 
        \beta_{49} &= \beta_{1,3} \cap \beta_{2,0} \cap \beta_{3,3} \cap \beta_{4,3} \\
        \beta_{50} &= \beta_{1,3} \cap \beta_{2,1} \cap \beta_{3,1} \cap \beta_{4,1}, & 
        \beta_{51} &= \beta_{1,3} \cap \beta_{2,1} \cap \beta_{3,1} \cap \beta_{4,3}, & 
        \beta_{52} &= \beta_{1,3} \cap \beta_{2,1} \cap \beta_{3,3} \cap \beta_{4,1}, & 
        \beta_{53} &= \beta_{1,3} \cap \beta_{2,1} \cap \beta_{3,3} \cap \beta_{4,3} \\
        \beta_{54} &= \beta_{1,3} \cap \beta_{2,3} \cap \beta_{3,0} \cap \beta_{4,0}, & 
        \beta_{55} &= \beta_{1,3} \cap \beta_{2,3} \cap \beta_{3,0} \cap \beta_{4,3}, & 
        \beta_{56} &= \beta_{1,3} \cap \beta_{2,3} \cap \beta_{3,1} \cap \beta_{4,1}, & 
        \beta_{57} &= \beta_{1,3} \cap \beta_{2,3} \cap \beta_{3,1} \cap \beta_{4,3} \\
        \beta_{58} &= \beta_{1,3} \cap \beta_{2,3} \cap \beta_{3,3} \cap \beta_{4,0}, & 
        \beta_{59} &= \beta_{1,3} \cap \beta_{2,3} \cap \beta_{3,3} \cap \beta_{4,1}, & 
        \beta_{60} &= \beta_{1,3} \cap \beta_{2,3} \cap \beta_{3,3} \cap \beta_{4,3}
    \end{aligned}
\end{equation}

Using this compact notation, the remaining sets $\beta_{i,j}$ can be expressed as follows,

\begin{subequations}
\begin{align}
 \beta_{1,0} &= \beta_{1}\cup\beta_{2}\cup\beta_{3}\cup\beta_{4}\cup\beta_{5}\cup\beta_{6}\cup\beta_{7}\cup\beta_{31}\cup\beta_{32}\cup\beta_{33}\cup\beta_{34}\cup\beta_{46}\cup\beta_{47}\cup\beta_{48}\cup\beta_{49},\label{eqA:24}\\
 \beta_{1,1} &= \beta_{16}\cup\beta_{17}\cup\beta_{18}\cup\beta_{19}\cup\beta_{20}\cup\beta_{21}\cup\beta_{22}\cup\beta_{35}\cup\beta_{36}\cup\beta_{37}\cup\beta_{38}\cup\beta_{50}\cup\beta_{51}\cup\beta_{52}\cup\beta_{53},\label{eqA:25}\\
 \beta_{1,2} &= \beta_{8}\cup\beta_{9}\cup\beta_{10}\cup\beta_{11}\cup\beta_{23}\cup\beta_{24}\cup\beta_{25}\cup\beta_{26}\cup\beta_{39}\cup\beta_{40}\cup\beta_{41}\cup\beta_{42}\cup\beta_{43}\cup\beta_{44}\cup\beta_{45},\label{eqA:26}\\
 \beta_{1,3} &= \beta_{12}\cup\beta_{13}\cup\beta_{14}\cup\beta_{15}\cup\beta_{27}\cup\beta_{28}\cup\beta_{29}\cup\beta_{30}\cup\beta_{54}\cup\beta_{55}\cup\beta_{56}\cup\beta_{57}\cup\beta_{58}\cup\beta_{59}\cup\beta_{60},\label{eqA:27}\\
 \beta_{2,0} &= \beta_{1}\cup\beta_{2}\cup\beta_{3}\cup\beta_{8}\cup\beta_{9}\cup\beta_{12}\cup\beta_{13}\cup\beta_{31}\cup\beta_{32}\cup\beta_{39}\cup\beta_{40}\cup\beta_{46}\cup\beta_{47}\cup\beta_{54}\cup\beta_{55},\label{eqA:28}\\
 \beta_{2,1} &= \beta_{16}\cup\beta_{17}\cup\beta_{18}\cup\beta_{23}\cup\beta_{24}\cup\beta_{27}\cup\beta_{28}\cup\beta_{35}\cup\beta_{36}\cup\beta_{41}\cup\beta_{42}\cup\beta_{50}\cup\beta_{51}\cup\beta_{56}\cup\beta_{57},\label{eqA:29}\\
 \beta_{2,2} &= \beta_{4}\cup\beta_{5}\cup\beta_{10}\cup\beta_{11}\cup\beta_{19}\cup\beta_{20}\cup\beta_{25}\cup\beta_{26}\cup\beta_{33}\cup\beta_{34}\cup\beta_{37}\cup\beta_{38}\cup\beta_{43}\cup\beta_{44}\cup\beta_{45},\label{eqA:30}\\
 \beta_{2,3} &= \beta_{6}\cup\beta_{7}\cup\beta_{14}\cup\beta_{15}\cup\beta_{21}\cup\beta_{22}\cup\beta_{29}\cup\beta_{30}\cup\beta_{48}\cup\beta_{49}\cup\beta_{52}\cup\beta_{53}\cup\beta_{58}\cup\beta_{59}\cup\beta_{60},\label{eqA:31}\\
 \beta_{3,0} &= \beta_{1}\cup\beta_{4}\cup\beta_{6}\cup\beta_{8}\cup\beta_{10}\cup\beta_{12}\cup\beta_{14}\cup\beta_{31}\cup\beta_{33}\cup\beta_{39}\cup\beta_{43}\cup\beta_{46}\cup\beta_{48}\cup\beta_{54}\cup\beta_{58},\label{eqA:32}\\
 \beta_{3,1} &= \beta_{16}\cup\beta_{19}\cup\beta_{21}\cup\beta_{23}\cup\beta_{25}\cup\beta_{27}\cup\beta_{29}\cup\beta_{35}\cup\beta_{37}\cup\beta_{41}\cup\beta_{44}\cup\beta_{50}\cup\beta_{52}\cup\beta_{56}\cup\beta_{59},\label{eqA:33}\\
 \beta_{3,2} &= \beta_{2}\cup\beta_{5}\cup\beta_{9}\cup\beta_{11}\cup\beta_{17}\cup\beta_{20}\cup\beta_{24}\cup\beta_{26}\cup\beta_{32}\cup\beta_{34}\cup\beta_{36}\cup\beta_{38}\cup\beta_{40}\cup\beta_{42}\cup\beta_{45},\label{eqA:34}\\
 \beta_{3,3} &= \beta_{3}\cup\beta_{7}\cup\beta_{13}\cup\beta_{15}\cup\beta_{18}\cup\beta_{22}\cup\beta_{28}\cup\beta_{30}\cup\beta_{47}\cup\beta_{49}\cup\beta_{51}\cup\beta_{53}\cup\beta_{55}\cup\beta_{57}\cup\beta_{60},\label{eqA:35}
\end{align}
\end{subequations}

The partition of $\Lambda_\beta$ into 60 disjoint subsets captures every deterministic outcome strategy for Bob and Charlie, for a fixed $\alpha_{i}$. This allows us to write the distribution as follows:
\begin{equation}\label{eqA:36}
    \begin{aligned}
        p(a_{+},b_{+},c_{+}) &= \sum_{\alpha_{1}} p(\alpha_{1}) \sum_{\beta_{1,0}} p(\beta_{1,0}) 
        + \sum_{\alpha_{2}} p(\alpha_{2}) \sum_{\beta_{2,0}} p(\beta_{2,0})
    \end{aligned}
\end{equation}
Using Eqs.~\eqref{eqA:16} and \eqref{eqA:24}, together with the additivity of probability for mutually exclusive sets, we can write

\begin{equation}\label{eqA:37}
\begin{aligned}
p(a_{+},b_{+},c_{+}) &= \sum_{\alpha_{1}} p(\alpha_{1}) \bigg(
    \sum_{\beta_{1}} p(\beta_{1}) + \sum_{\beta_{2}} p(\beta_{2}) + \sum_{\beta_{3}} p(\beta_{3}) 
    + \sum_{\beta_{4}} p(\beta_{4}) + \sum_{\beta_{5}} p(\beta_{5}) 
    + \sum_{\beta_{6}} p(\beta_{6}) + \sum_{\beta_{7}} p(\beta_{7}) + \sum_{\beta_{8}} p(\beta_{8}) \\
    &\quad + \sum_{\beta_{9}} p(\beta_{9}) + \sum_{\beta_{10}} p(\beta_{10}) + \sum_{\beta_{11}} p(\beta_{11}) 
    + \sum_{\beta_{12}} p(\beta_{12}) + \sum_{\beta_{13}} p(\beta_{13}) + \sum_{\beta_{14}} p(\beta_{14}) 
    + \sum_{\beta_{15}} p(\beta_{15}) \bigg) \\
    &+ \sum_{\alpha_{2}} p(\alpha_{2}) \bigg(
    \sum_{\beta_{1}} p(\beta_{1}) + \sum_{\beta_{2}} p(\beta_{2}) + \sum_{\beta_{3}} p(\beta_{3}) 
    + \sum_{\beta_{4}} p(\beta_{4}) + \sum_{\beta_{5}} p(\beta_{5}) 
    + \sum_{\beta_{6}} p(\beta_{6}) + \sum_{\beta_{7}} p(\beta_{7}) + \sum_{\beta_{31}} p(\beta_{31}) \\
    &\quad + \sum_{\beta_{32}} p(\beta_{32}) + \sum_{\beta_{33}} p(\beta_{33}) + \sum_{\beta_{34}} p(\beta_{34}) 
    + \sum_{\beta_{46}} p(\beta_{46}) + \sum_{\beta_{47}} p(\beta_{47}) + \sum_{\beta_{48}} p(\beta_{48}) 
    + \sum_{\beta_{49}} p(\beta_{49}) \bigg)
\end{aligned}
\end{equation}
Since each $\alpha$ and $\beta$ term is summed over its respective disjoint set, we obtain,\footnote{We slightly abuse notation by keeping the same symbol after summing over an index: e.g., we write $\sum_{\alpha_i} p(\alpha_i)=p(\alpha_i)$ as shorthand for $\sum_{\alpha_i} p(\alpha_i)=p(\alpha_i')$, and similarly $\sum_{\beta_i} p(\beta_i)=p(\beta_i)$ for $\sum_{\beta_i} p(\beta_i)=p(\beta_i')$. Introducing new symbols at each step would unnecessarily clutter the notation.}
\begin{subequations}
\allowdisplaybreaks[4]
\begin{align}
 &p(a_{+},b_{+},c_{+}) = p(\alpha_{1})\Big(p(\beta_{1})+p(\beta_{2})+p(\beta_{3})+p(\beta_{4})+p(\beta_{5})+p(\beta_{6})+p(\beta_{7})\notag\\
 &\qquad +p(\beta_{8})+p(\beta_{9})+p(\beta_{10})+p(\beta_{11})+p(\beta_{12})+p(\beta_{13})+p(\beta_{14})+p(\beta_{15})\Big)\notag\\
 &\qquad +p(\alpha_{2})\Big(p(\beta_{1})+p(\beta_{2})+p(\beta_{3})+p(\beta_{4})+p(\beta_{5})+p(\beta_{6})+p(\beta_{7})\notag\\
 &\qquad\quad +p(\beta_{31})+p(\beta_{32})+p(\beta_{33})+p(\beta_{34})+p(\beta_{46})+p(\beta_{47})+p(\beta_{48})+p(\beta_{49})\Big)\label{eqA:38}\\
 &p(a_{+},b_{+},c_{-}) = p(\alpha_{1})\Big(p(\beta_{16})+p(\beta_{17})+p(\beta_{18})+p(\beta_{19})+p(\beta_{20})+p(\beta_{21})+p(\beta_{22})\notag\\
 &\qquad +p(\beta_{23})+p(\beta_{24})+p(\beta_{25})+p(\beta_{26})+p(\beta_{27})+p(\beta_{28})+p(\beta_{29})+p(\beta_{30})\Big)\notag\\
 &\qquad +p(\alpha_{2})\Big(p(\beta_{16})+p(\beta_{17})+p(\beta_{18})+p(\beta_{19})+p(\beta_{20})+p(\beta_{21})+p(\beta_{22})\notag\\
 &\qquad\quad +p(\beta_{35})+p(\beta_{36})+p(\beta_{37})+p(\beta_{38})+p(\beta_{50})+p(\beta_{51})+p(\beta_{52})+p(\beta_{53})\Big)\label{eqA:39}\\
 &p(a_{-},b_{+},c_{+}) = p(\alpha_{3})\Big(p(\beta_{1})+p(\beta_{2})+p(\beta_{3})+p(\beta_{8})+p(\beta_{9})+p(\beta_{12})+p(\beta_{13})\notag\\
 &\qquad +p(\beta_{31})+p(\beta_{32})+p(\beta_{39})+p(\beta_{40})+p(\beta_{46})+p(\beta_{47})+p(\beta_{54})+p(\beta_{55})\Big)\notag\\
 &\qquad +p(\alpha_{4})\Big(p(\beta_{1})+p(\beta_{4})+p(\beta_{6})+p(\beta_{8})+p(\beta_{10})+p(\beta_{12})+p(\beta_{14})\notag\\
 &\qquad\quad +p(\beta_{31})+p(\beta_{33})+p(\beta_{39})+p(\beta_{43})+p(\beta_{46})+p(\beta_{48})+p(\beta_{54})+p(\beta_{58})\Big)\label{eqA:40}\\
 &p(a_{-},b_{+},c_{-}) = p(\alpha_{3})\Big(p(\beta_{16})+p(\beta_{17})+p(\beta_{18})+p(\beta_{23})+p(\beta_{24})+p(\beta_{27})+p(\beta_{28})\notag\\
 &\qquad +p(\beta_{35})+p(\beta_{36})+p(\beta_{41})+p(\beta_{42})+p(\beta_{50})+p(\beta_{51})+p(\beta_{56})+p(\beta_{57})\Big)\notag\\
 &\qquad +p(\alpha_{4})\Big(p(\beta_{16})+p(\beta_{19})+p(\beta_{21})+p(\beta_{23})+p(\beta_{25})+p(\beta_{27})+p(\beta_{29})\notag\\
 &\qquad\quad +p(\beta_{35})+p(\beta_{37})+p(\beta_{41})+p(\beta_{44})+p(\beta_{50})+p(\beta_{52})+p(\beta_{56})+p(\beta_{59})\Big)\label{eqA:41}\\
 &p(a_{+},b_{-},c_{+}) = p(\alpha_{1})\Big(p(\beta_{31})+p(\beta_{32})+p(\beta_{33})+p(\beta_{34})+p(\beta_{35})+p(\beta_{36})+p(\beta_{37})\notag\\
 &\qquad +p(\beta_{38})+p(\beta_{39})+p(\beta_{40})+p(\beta_{41})+p(\beta_{42})+p(\beta_{43})+p(\beta_{44})+p(\beta_{45})\Big)\notag\\
 &\qquad +p(\alpha_{3})\Big(p(\beta_{4})+p(\beta_{5})+p(\beta_{10})+p(\beta_{11})+p(\beta_{19})+p(\beta_{20})+p(\beta_{25})\notag\\
 &\qquad\quad +p(\beta_{26})+p(\beta_{33})+p(\beta_{34})+p(\beta_{37})+p(\beta_{38})+p(\beta_{43})+p(\beta_{44})+p(\beta_{45})\Big)\label{eqA:42}\\
 &p(a_{+},b_{-},c_{-}) = p(\alpha_{1})\Big(p(\beta_{46})+p(\beta_{47})+p(\beta_{48})+p(\beta_{49})+p(\beta_{50})+p(\beta_{51})+p(\beta_{52})\notag\\
 &\qquad +p(\beta_{53})+p(\beta_{54})+p(\beta_{55})+p(\beta_{56})+p(\beta_{57})+p(\beta_{58})+p(\beta_{59})+p(\beta_{60})\Big)\notag\\
 &\qquad +p(\alpha_{3})\Big(p(\beta_{6})+p(\beta_{7})+p(\beta_{14})+p(\beta_{15})+p(\beta_{21})+p(\beta_{22})+p(\beta_{29})\notag\\
 &\qquad\quad +p(\beta_{30})+p(\beta_{48})+p(\beta_{49})+p(\beta_{52})+p(\beta_{53})+p(\beta_{58})+p(\beta_{59})+p(\beta_{60})\Big)\label{eqA:43}\\
 &p(a_{-},b_{-},c_{+}) = p(\alpha_{2})\Big(p(\beta_{8})+p(\beta_{9})+p(\beta_{10})+p(\beta_{11})+p(\beta_{23})+p(\beta_{24})+p(\beta_{25})\notag\\
 &\qquad +p(\beta_{26})+p(\beta_{39})+p(\beta_{40})+p(\beta_{41})+p(\beta_{42})+p(\beta_{43})+p(\beta_{44})+p(\beta_{45})\Big)\notag\\
 &\qquad +p(\alpha_{4})\Big(p(\beta_{2})+p(\beta_{5})+p(\beta_{9})+p(\beta_{11})+p(\beta_{17})+p(\beta_{20})+p(\beta_{24})\notag\\
 &\qquad\quad +p(\beta_{26})+p(\beta_{32})+p(\beta_{34})+p(\beta_{36})+p(\beta_{38})+p(\beta_{40})+p(\beta_{42})+p(\beta_{45})\Big)\label{eqA:44}\\
 &p(a_{-},b_{-},c_{-}) = p(\alpha_{2})\Big(p(\beta_{12})+p(\beta_{13})+p(\beta_{14})+p(\beta_{15})+p(\beta_{27})+p(\beta_{28})+p(\beta_{29})\notag\\
 &\qquad +p(\beta_{30})+p(\beta_{54})+p(\beta_{55})+p(\beta_{56})+p(\beta_{57})+p(\beta_{58})+p(\beta_{59})+p(\beta_{60})\Big)\notag\\
 &\qquad +p(\alpha_{4})\Big(p(\beta_{3})+p(\beta_{7})+p(\beta_{13})+p(\beta_{15})+p(\beta_{18})+p(\beta_{22})+p(\beta_{28})\notag\\
 &\qquad\quad +p(\beta_{30})+p(\beta_{47})+p(\beta_{49})+p(\beta_{51})+p(\beta_{53})+p(\beta_{55})+p(\beta_{57})+p(\beta_{60})\Big)\label{eqA:45}
\end{align}
\end{subequations}

The normalization and positivity conditions provide the following equations,

\begin{equation}\label{eqA:46}
    \begin{aligned}
         \sum_{i=1}^{4} p(\alpha_{i}) = 1,&\qquad
         \sum_{j=1}^{60} p(\beta_{j}) = 1,&\qquad
          \sum_{k,l,m \in \{+,-\}} p(a_{k}, b_{l}, c_{m}) = 1
    \end{aligned}
\end{equation}
and, 
\begin{equation}\label{eqA:47}
    \begin{aligned}
         p(\alpha_{i}) \geq 0,&\qquad
         p(\beta_{j}) \geq 0,&\qquad
         p(a_{k}, b_{l}, c_{m}) \geq 0\; \forall i, j, k, l, m
    \end{aligned}
\end{equation}

Before proceeding further, we simplify the notation as follows. We set $p(\alpha_{i})=r_{i}$ (with $i\in\{1,2,3,4\}$) and $p(\beta_{j})=s_{j}$ (with $j\in\{1,...,60\}$). With this notation, Eqs.~\eqref{eqA:38}--\eqref{eqA:45} can be rewritten as follows:

\begin{subequations}\label{eqC:1}
\allowdisplaybreaks[4]
\begin{align}
 p(a_{+},b_{+},c_{+}) &= r_{1}\bigl(s_1+s_2+s_3+s_4+s_5+s_6+s_7+s_8+s_9+s_{10}+s_{11}+s_{12}+s_{13}+s_{14}+s_{15}\bigr)\notag\\
       &\quad + r_{2}\bigl(s_1+s_2+s_3+s_4+s_5+s_6+s_7+s_{31}+s_{32}+s_{33}+s_{34}+s_{46}+s_{47}+s_{48}+s_{49}\bigr),\label{eqC:1a}\\
 p(a_{+},b_{+},c_{-}) &= r_{1}\bigl(s_{16}+s_{17}+s_{18}+s_{19}+s_{20}+s_{21}+s_{22}+s_{23}+s_{24}+s_{25}+s_{26}+s_{27}+s_{28}+s_{29}+s_{30}\bigr)\notag\\
       &\quad + r_{2}\bigl(s_{16}+s_{17}+s_{18}+s_{19}+s_{20}+s_{21}+s_{22}+s_{35}+s_{36}+s_{37}+s_{38}+s_{50}+s_{51}+s_{52}+s_{53}\bigr),\label{eqC:1b}\\
 p(a_{-},b_{+},c_{+}) &= r_{3}\bigl(s_1+s_2+s_3+s_8+s_9+s_{12}+s_{13}+s_{31}+s_{32}+s_{39}+s_{40}+s_{46}+s_{47}+s_{54}+s_{55}\bigr)\notag\\
       &\quad + r_{4}\bigl(s_1+s_4+s_6+s_8+s_{10}+s_{12}+s_{14}+s_{31}+s_{33}+s_{39}+s_{43}+s_{46}+s_{48}+s_{54}+s_{58}\bigr),\label{eqC:1c}\\
 p(a_{-},b_{+},c_{-}) &= r_{3}\bigl(s_{16}+s_{17}+s_{18}+s_{23}+s_{24}+s_{27}+s_{28}+s_{35}+s_{36}+s_{41}+s_{42}+s_{50}+s_{51}+s_{56}+s_{57}\bigr)\notag\\
       &\quad + r_{4}\bigl(s_{16}+s_{19}+s_{21}+s_{23}+s_{25}+s_{27}+s_{29}+s_{35}+s_{37}+s_{41}+s_{44}+s_{50}+s_{52}+s_{56}+s_{59}\bigr),\label{eqC:1d}\\
 p(a_{+},b_{-},c_{+}) &= r_{1}\bigl(s_{31}+s_{32}+s_{33}+s_{34}+s_{35}+s_{36}+s_{37}+s_{38}+s_{39}+s_{40}+s_{41}+s_{42}+s_{43}+s_{44}+s_{45}\bigr)\notag\\
       &\quad + r_{3}\bigl(s_4+s_5+s_{10}+s_{11}+s_{19}+s_{20}+s_{25}+s_{26}+s_{33}+s_{34}+s_{37}+s_{38}+s_{43}+s_{44}+s_{45}\bigr),\label{eqC:1e}\\
 p(a_{+},b_{-},c_{-}) &= r_{1}\bigl(s_{46}+s_{47}+s_{48}+s_{49}+s_{50}+s_{51}+s_{52}+s_{53}+s_{54}+s_{55}+s_{56}+s_{57}+s_{58}+s_{59}+s_{60}\bigr)\notag\\
       &\quad + r_{3}\bigl(s_6+s_7+s_{14}+s_{15}+s_{21}+s_{22}+s_{29}+s_{30}+s_{48}+s_{49}+s_{52}+s_{53}+s_{58}+s_{59}+s_{60}\bigr),\label{eqC:1f}\\
 p(a_{-},b_{-},c_{+}) &= r_{2}\bigl(s_8+s_9+s_{10}+s_{11}+s_{23}+s_{24}+s_{25}+s_{26}+s_{39}+s_{40}+s_{41}+s_{42}+s_{43}+s_{44}+s_{45}\bigr)\notag\\
       &\quad + r_{4}\bigl(s_2+s_5+s_9+s_{11}+s_{17}+s_{20}+s_{24}+s_{26}+s_{32}+s_{34}+s_{36}+s_{38}+s_{40}+s_{42}+s_{45}\bigr),\label{eqC:1g}\\
 p(a_{-},b_{-},c_{-}) &= r_{2}\bigl(s_{12}+s_{13}+s_{14}+s_{15}+s_{27}+s_{28}+s_{29}+s_{30}+s_{54}+s_{55}+s_{56}+s_{57}+s_{58}+s_{59}+s_{60}\bigr)\notag\\
       &\quad + r_{4}\bigl(s_3+s_7+s_{13}+s_{15}+s_{18}+s_{22}+s_{28}+s_{30}+s_{47}+s_{49}+s_{51}+s_{53}+s_{55}+s_{57}+s_{60}\bigr).\label{eqC:1h}
\end{align}
\end{subequations}
This construction reduces the classical causal structure of the UC scenario in Eq.~\eqref{eqA:1}, for binary outcomes, $a\in \{a_{\pm}\}$, $b\in \{b_{\pm}\}$ and $c\in \{c_{\pm}\}$ into the finite set of hidden-variable weights $\{r_i\}_{i=1,..,4}$ and $\{s_j\}_{j=1,..,60}$, with the observed probabilities written explicitly in Eq.~\eqref{eqC:1}.

\section{Proof of Theorem~1}\label{app:B}

\begingroup
\setlength{\abovedisplayskip}{4pt}
\setlength{\belowdisplayskip}{4pt}
\setlength{\abovedisplayshortskip}{2pt}
\setlength{\belowdisplayshortskip}{2pt}
\setlength{\jot}{2pt}
\setcounter{theorem}{0} 

Here, we provide a complete proof of Theorem~\ref{Theorem 2} by showing that the witness functional $\mathcal W$ introduced in the main text is real and nonnegative for every classical distribution compatible with the model introduced in Section~\ref{A}. The Theorem~\ref{Theorem 2} is stated as follows,
\begin{theorem}
Consider the following functional (up to relabeling symmetries):
\begin{equation}\label{eqC:5}
\mathcal{W}=2M\Bigl(R+D-2p(a_{-},b_{-},c_{+})-2m\Bigr)+G^{2},
\end{equation}
where
\begin{equation*}
\begin{aligned}
R &:= 1-p(a_{+},b_{-},c_{+})-p(a_{-},b_{-},c_{-}),\\
D &:= \sqrt{R^{2}-4p(a_{+},b_{-},c_{+})\,p(a_{-},b_{-},c_{-})},\\
M &:= \max\bigl(p(a_{+},b_{+},c_{+}),\,p(a_{-},b_{+},c_{-})\bigr),\\
m &:= \min\bigl(p(a_{+},b_{+},c_{+}),\,p(a_{-},b_{+},c_{-})\bigr),\\
G &:= p(a_{+},b_{+},c_{-})+p(a_{-},b_{+},c_{+})+p(a_{+},b_{-},c_{-}).
\end{aligned}
\end{equation*}
For every probability distribution that admits the UC causal model in Eq.~\eqref{eqA:1}, the quantity $\mathcal{W}$ is real and non-negative, i.e., $\mathcal{W}\ge 0$.
\end{theorem}
\begin{proof}
The proof of this theorem consists of two parts. First we establish $\mathcal{W}$ is real and then, we prove  $\mathcal{W}\geq 0$. To do this we first prove following two Lemmas, Lemma~\ref{Lemma 1} and Lemma~\ref{Lemma 2}.

For the proof of first part, observe that $D$ is the only term raised to the power $\half$. Therefore to prove $\mathcal{W}$ real, it suffices to show that
\begin{eqnarray}\label{eq:8}4p(a_{+},b_{-},c_{+})p(a_{-},b_{-},c_{-})\leq R^2 
\end{eqnarray}
which can be further  simplified as
\begin{equation}\label{eq:9}
    F:=\sqrt{p(a_{+},b_{-},c_{+})} + \sqrt{p(a_{-},b_{-},c_{-})} \leq 1.
\end{equation}
This is proved in the following Lemma~\ref{Lemma 1}.

\begin{lemma}\label{Lemma 1}
The causal structure associated with Eq.~\eqref{eqA:1} is constrained by the inequality (up to relabeling symmetries), $F\leq 1$. 
\end{lemma}

\begin{proof}
From Eq.~\eqref{eqC:1} we can write
\begin{equation}
 p(a_{+},b_{-},c_{+})=r_1s_{t_{1}}+r_3s_{t_{2}}
 \le (r_1+r_3)\bigl(s_{t_{1}}+s_{t_{2}}\bigr)
\end{equation}
and
\begin{equation}
 p(a_{-},b_{-},c_{-})=r_2s_{t'_{1}}+r_4s_{t'_{2}}
 \le (r_2+r_4)\bigl(s_{t'_{1}}+s_{t'_{2}}\bigr).
\end{equation}
Here, $s_{t_{1}},s_{t_{2}},s_{t'_{1}},s_{t'_{2}}$ denote the nonnegative partial sums of the hidden-variable weights $\{s_j\}$ that appear in the corresponding blocks in Eq.~\eqref{eqC:1e} and Eq.~\eqref{eqC:1h}. Explicitly,
\begin{equation}
\begin{aligned}
 s_{t_{1}} &:= s_{31}+s_{32}+s_{33}+s_{34}+s_{35}+s_{36}+s_{37}+s_{38}+s_{39}+s_{40}+s_{41}+s_{42}+s_{43}+s_{44}+s_{45},\\
 s_{t_{2}} &:= s_{4}+s_{5}+s_{10}+s_{11}+s_{19}+s_{20}+s_{25}+s_{26}+s_{33}+s_{34}+s_{37}+s_{38}+s_{43}+s_{44}+s_{45},\\
 s_{t'_{1}} &:= s_{12}+s_{13}+s_{14}+s_{15}+s_{27}+s_{28}+s_{29}+s_{30}+s_{54}+s_{55}+s_{56}+s_{57}+s_{58}+s_{59}+s_{60},\\
 s_{t'_{2}} &:= s_{3}+s_{7}+s_{13}+s_{15}+s_{18}+s_{22}+s_{28}+s_{30}+s_{47}+s_{49}+s_{51}+s_{53}+s_{55}+s_{57}+s_{60}.
\end{aligned}
\end{equation}
In particular, the indices contributing to $\{s_{t_{1}},s_{t_{2}}\}$ are disjoint from those contributing to $\{s_{t'_{1}},s_{t'_{2}}\}$, so these sums share no common $s_j$ terms. Therefore
\begin{equation}
F\le \sqrt{(r_1+r_3)\bigl(s_{t_{1}}+s_{t_{2}}\bigr)}+\sqrt{(r_2+r_4)\bigl(s_{t'_{1}}+s_{t'_{2}}\bigr)}.
\end{equation}
Applying Cauchy--Schwarz and using the normalizations $\sum_i r_i=1$ and $\sum_j s_j=1$ gives
\begin{equation}
\begin{aligned}
F
&\le \sqrt{(r_1+r_2+r_3+r_4)\bigl(s_{t_{1}}+s_{t_{2}}+s_{t'_{1}}+s_{t'_{2}}\bigr)}\le 1,
\end{aligned}
\end{equation}

This proves the lemma.
\end{proof}
To prove $\mathcal{W}\ge 0$, we introduce auxiliary quantities. We define,

\begin{equation}\label{eqC:2}
\mathcal S_0 := \begin{aligned}[t]
& s_{1}+s_{2}+s_{4}+s_{5}+s_{8}+s_{9}+s_{10}+s_{11}+s_{16}+s_{17}+s_{19}+s_{20}+s_{23}+s_{24}+s_{25}+s_{26}\\
& +s_{31}+s_{32}+s_{33}+s_{34}+s_{35}+s_{36}+s_{37}+s_{38}+s_{39}+s_{40}+s_{41}+s_{42}+s_{43}+s_{44}+s_{45}
\end{aligned}
\end{equation}
and  
\begin{equation}
\mathcal S_1 := \begin{aligned}[t]
& s_{3}+s_{6}+s_{7}+s_{12}+s_{13}+s_{14}+s_{15}+s_{18}+s_{21}+s_{22}+s_{27}+s_{28}+s_{29}+s_{30}\\
& +s_{46}+s_{47}+s_{48}+s_{49}+s_{50}+s_{51}+s_{52}+s_{53}+s_{54}+s_{55}+s_{56}+s_{57}+s_{58}+s_{59}+s_{60}
\end{aligned}
\end{equation}
Note that $\mathcal S_0+\mathcal S_1=\sum_{j=1}^{60}s_j=1$. Next, we define six partial sums, each consisting of terms from $\mathcal S_1$:
\begin{equation}
U_0 := s_{3}+s_{6}+s_{7}+s_{12}+s_{13}+s_{14}+s_{15},
\end{equation}
\begin{equation}
U_1 := s_{18}+s_{21}+s_{22}+s_{27}+s_{28}+s_{29}+s_{30},
\end{equation}
\begin{equation}
U_2 := s_{46}+s_{47}+s_{48}+s_{49}+s_{50}+s_{51}+s_{52}+s_{53}+s_{54}+s_{55}+s_{56}+s_{57}+s_{58}+s_{59}+s_{60},
\end{equation}
\begin{equation}
V_0 := s_{18}+s_{27}+s_{28}+s_{50}+s_{51}+s_{56}+s_{57},
\end{equation}
\begin{equation}
V_1 := s_{3}+s_{12}+s_{13}+s_{46}+s_{47}+s_{54}+s_{55},
\end{equation}
\begin{equation}
V_2 := s_{6}+s_{7}+s_{14}+s_{15}+s_{21}+s_{22}+s_{29}+s_{30}+s_{48}+s_{49}+s_{52}+s_{53}+s_{58}+s_{59}+s_{60}.
\end{equation}
In addition, we define
\begin{equation}
T_0 := s_{3}+s_{6}+s_{7}+s_{12}+s_{13}+s_{14}+s_{15}+s_{46}+s_{47}+s_{48}+s_{49}+s_{54}+s_{55}+s_{58}+s_{60},
\end{equation}
\begin{equation}
T_1 := s_{18}+s_{21}+s_{22}+s_{27}+s_{28}+s_{29}+s_{30}+s_{50}+s_{51}+s_{52}+s_{53}+s_{56}+s_{57}+s_{59}.
\end{equation}
The triples $(U_0,U_1,U_2)$ and $(V_0,V_1,V_2)$, and the pair $(T_0,T_1)$ are disjoint and each has union $\mathcal S_1$. Consequently,
\begin{equation}\label{eqC:3}
U_0+U_1+U_2=\mathcal S_1,\qquad
V_0+V_1+V_2=\mathcal S_1,\qquad
T_0+T_1=\mathcal S_1.
\end{equation}
Finally, we define the following quantities:
\begin{equation}\label{eqC:4}
\begin{alignedat}{4}
 x_1&:=r_1U_0, &\qquad x_2&:=r_3V_0, &\qquad x_3&:=r_1U_1, &\qquad x_4&:=r_3V_1,\\
 X&:=(r_1+r_3)\,\mathcal S_1, & X'&:=(r_2+r_4)\,\mathcal S_0, & R&:=1-p(a_{+},b_{-},c_{+})-p(a_{-},b_{-},c_{-}).
\end{alignedat}
\end{equation}

Next, we present a lemma that establishes identities and inequalities that relate selected observed probabilities to these auxiliary quantities, yielding a tight lower bound on the square-root term $D$. The lemma is stated as follows.
\begin{lemma}\label{Lemma 2}
Under the preceding definitions, the observed probabilities in a UC classical model satisfy the following relations,
\begin{enumerate}[label=(\alph*), itemsep=0pt, topsep=2pt]
\item\label{Lemma a} $p(a_{+},b_{+},c_{+})\ge x_1$, $p(a_{-},b_{+},c_{-})\ge x_2$, $p(a_{+},b_{+},c_{-})\ge x_3$, $p(a_{-},b_{+},c_{+})\ge x_4$, and $p(a_{+},b_{-},c_{-})=r_1U_2+r_3V_2$.
\item\label{Lemma b} $p(a_{+},b_{-},c_{+})\le (r_1+r_3)\mathcal S_0$ and $p(a_{-},b_{-},c_{-})\le (r_2+r_4)\mathcal S_1$.
\item\label{Lemma c} $X=x_1+x_2+x_3+x_4+p(a_{+},b_{-},c_{-})$.
\item\label{Lemma d} $X+X'+(r_1+r_3)\mathcal S_0+(r_2+r_4)\mathcal S_1=1$.
\item\label{Lemma e} $D\ge R-2X$.
\item\label{Lemma f} Let $V:=X-x_1-x_2$. Then $V=x_3+x_4+p(a_{+},b_{-},c_{-})\ge0$ and $V^2\ge 4x_1x_2$.
\end{enumerate}
\end{lemma}
\begin{proof}
\begin{enumerate}[label=(\alph*), itemsep=2pt, topsep=2pt]
\item In $p(a_{+},b_{+},c_{+})$ in Eq.~\eqref{eqC:1a}, the corresponding block of $s$ multiplied by $r_{1}$ includes all terms appearing in $U_{0}$ (and additional ones), so $p(a_{+},b_{+},c_{+})\ge r_1U_0=x_1$. The same reasoning applies to $p(a_{-},b_{+},c_{-})$, $p(a_{+},b_{+},c_{-})$, and $p(a_{-},b_{+},c_{+})$ in Eq.~\eqref{eqC:1}. Finally, by definition, $p(a_{+},b_{-},c_{-})=r_1U_2+r_3V_2$.
\item In $p(a_{+},b_{-},c_{+})$ in Eq.~\eqref{eqC:1e}, all terms in the blocks of $s$ multiplied by $r_1$ and $r_3$ are contained in $\mathcal S_0$, so $p(a_{+},b_{-},c_{+})\le (r_1+r_3)\mathcal S_0$. Likewise,  $p(a_{-},b_{-},c_{-})$ in Eq.\eqref{eqC:1h}, all terms in the blocks of $s$ multiplied by $r_2$ and $r_4$ are contained in $\mathcal S_1$, so $p(a_{-},b_{-},c_{-})\le (r_2+r_4)\mathcal S_1$.
\item Using Eq.~\eqref{eqC:3} and Lemma~\ref{Lemma 2}\ref{Lemma a},
\begin{equation}
\begin{aligned}
X
&=r_1(U_0+U_1+U_2)+r_3(V_0+V_1+V_2)\\
&=(x_1+x_3+r_1U_2)+(x_2+x_4+r_3V_2)=x_1+x_2+x_3+x_4+p(a_{+},b_{-},c_{-}).
\end{aligned}
\end{equation}
\item Expanding the expression yields $\bigl((r_1+r_3)+(r_2+r_4)\bigr)(\mathcal S_0+\mathcal S_1)$, and applying the normalization conditions for $r$ and $s$ gives $X+X'+(r_1+r_3)\mathcal S_0+(r_2+r_4)\mathcal S_1=1$.

\item By Lemma~\ref{Lemma 2}\ref{Lemma b}, $p(a_{+},b_{-},c_{+})\,p(a_{-},b_{-},c_{-})\le (r_1+r_3)(r_2+r_4)\mathcal S_0\mathcal S_1=XX'$. Moreover, Lemma~\ref{Lemma 2}\ref{Lemma b} and Lemma~\ref{Lemma 2}\ref{Lemma d} give
\begin{equation}
R=1-p(a_{+},b_{-},c_{+})-p(a_{-},b_{-},c_{-})\ge X+X',\qquad\text{hence } X'\le R-X.
\end{equation}
Therefore
\begin{equation}
\begin{aligned}
D^2
&=R^2-4p(a_{+},b_{-},c_{+})\,p(a_{-},b_{-},c_{-})
\ge R^2-4XX'
\ge R^2-4X(R-X)=(R-2X)^2,
\end{aligned}
\end{equation}
Since Lemma \ref{Lemma 1} gives $F\le 1$ which implies that $D \ge 0$, we have $D \ge |R-2X| \ge R-2X$.
\item First, by Lemma~\ref{Lemma 2}\ref{Lemma c}, $V=x_3+x_4+p(a_{+},b_{-},c_{-})\ge0$. Moreover, $U_0\subseteq T_0$ and $V_0\subseteq T_1$, hence
\begin{equation}
x_1=r_1U_0\le r_1T_0,\qquad x_2=r_3V_0\le r_3T_1.
\end{equation}
Applying Cauchy--Schwarz to $(\sqrt{r_1},\sqrt{r_3})$ and $(\sqrt{T_0},\sqrt{T_1})$ and by using Eq.~\eqref{eqC:3},
\begin{equation}
\begin{aligned}
\sqrt{x_1}+\sqrt{x_2}
&\le \sqrt{r_1T_0}+\sqrt{r_3T_1}\\
&\le \sqrt{(r_1+r_3)(T_0+T_1)}=\sqrt{X}.
\end{aligned}
\end{equation}
Because all quantities are nonnegative, we can square both sides to get $x_1+x_2+2\sqrt{x_1x_2}\le X$, which is equivalent to $2\sqrt{x_1x_2}\le V$. As $V\ge0$, it follows that $V^2\ge 4x_1x_2$.
\end{enumerate}
\end{proof}

With these identities and inequalities in Lemma~\ref{Lemma 2}, we will now prove that $\mathcal{W}\geq 0$. From normalization,
\begin{equation}
\begin{aligned}
R&=1-p(a_{+},b_{-},c_{+})-p(a_{-},b_{-},c_{-})\\
 &=p(a_{+},b_{+},c_{+})+p(a_{+},b_{+},c_{-})+p(a_{-},b_{+},c_{+})+p(a_{-},b_{+},c_{-})+p(a_{+},b_{-},c_{-})+p(a_{-},b_{-},c_{+})\\
 &=p(a_{+},b_{+},c_{+})+p(a_{-},b_{+},c_{-})+G+p(a_{-},b_{-},c_{+}).
\end{aligned}
\end{equation}
Since $p(a_{+},b_{+},c_{+})+p(a_{-},b_{+},c_{-})=M+m$, we can rewrite this as $R=M+m+G+p(a_{-},b_{-},c_{+})$. Combining this with Lemma~\ref{Lemma 2}\ref{Lemma e} yields
\begin{equation}
\begin{aligned}
R+D-2m-2p(a_{-},b_{-},c_{+})
&\ge 2R-2X-2m-2p(a_{-},b_{-},c_{+})
= 2(M+G-X).
\end{aligned}
\end{equation}
Since $2M\ge0$ and $G^2+4MG+4M^2=(G+2M)^2$, it follows that
\begin{equation}
\mathcal W
\ge G^2+4M(M+G-X)
= (G+2M)^2-4MX.
\end{equation}
Next, Lemma~\ref{Lemma 2}\ref{Lemma f} gives $V:=X-x_1-x_2\ge0$, and Lemma~\ref{Lemma 2}\ref{Lemma a} together with Lemma~\ref{Lemma 2}\ref{Lemma c} implies
\begin{equation}
G-V=\bigl(p(a_{+},b_{+},c_{-})-x_3\bigr)+\bigl(p(a_{-},b_{+},c_{+})-x_4\bigr)\ge0.
\end{equation}
Hence $G+2M\ge V+2M\ge0$, and therefore
\begin{equation}
\begin{aligned}
(G+2M)^2-4MX
&\ge (V+2M)^2-4M(x_1+x_2+V)\\
&= V^2+4M^2-4M(x_1+x_2).
\end{aligned}
\end{equation}
Finally, Lemma~\ref{Lemma 2}\ref{Lemma f} gives $V^2\ge 4x_1x_2$, so
\begin{equation}
\mathcal W
\ge 4x_1x_2+4M^2-4Mx_1-4Mx_2
=4\,(M-x_1)(M-x_2).
\end{equation}
Since $M\ge p(a_{+},b_{+},c_{+})\ge x_1$ and $M\ge p(a_{-},b_{+},c_{-})\ge x_2$ by Lemma~\ref{Lemma 2}\ref{Lemma a}, we conclude that
\begin{equation}
\mathcal W\ge 4\,(M-x_1)(M-x_2)\ge0.
\end{equation}
Moreover, the minimum value $0$ is achieved, for instance, when $p(a_{-},b_{-},c_{+})=1$ (e.g., by choosing $r_4=1$ and $s_{11}=1$). This completes the proof.
\end{proof}

This concludes the complete proof of Theorem~\ref{Theorem 2} by showing that the witness is real and nonnegative for all classical distributions compatible with the UC scenario.

\section{Proof of Theorem 2}\label{app:C}
In this section, we relax the fully deterministic model by assuming that Alice’s and Charlie’s response functions are deterministic, whereas Bob’s remains stochastic. This yields  inequalities that reduces the number of free variables from 62 to 6. This approach offers an alternative way to characterize classicality in the UC scenario. As noted for Alice in Section~\ref{A}, an analogous observation applies to Charlie: his response function depends only on the hidden variable $\beta$ and on Bob’s outcome. Since each party has binary outcomes, for any fixed value of $b$ the state space $\Lambda_\beta$ of $\beta$ is split into two subsets. Based on this, we introduce the following definition.
\begin{definition}
We define the sets
\begin{equation}\label{eqD:beta-sets}
\begin{aligned}
\beta_{00} &= \{\beta : p(c_{+} \mid b_{+},\beta)=1\}, & \beta_{01} &= \{\beta : p(c_{-} \mid b_{+},\beta)=1\}, \\
\beta_{10} &= \{\beta : p(c_{+} \mid b_{-},\beta)=1\}, & \beta_{11} &= \{\beta : p(c_{-} \mid b_{-},\beta)=1\}.
\end{aligned}
\end{equation}
This yields a partition of $\Lambda_\beta$ corresponding to Charlie's deterministic response functions.
\end{definition}

Note that Eq.~\eqref{eqD:beta-sets} directly implies:
\begin{equation}\label{eqD:beta-partition}
    \begin{aligned}
        \beta_{00} \cap \beta_{01} = \emptyset, &\qquad
        \beta_{10} \cap \beta_{11} = \emptyset, &\qquad
        \beta_{00} \cup \beta_{01}=\beta_{10} \cup \beta_{11}=\Lambda_\beta
    \end{aligned}
\end{equation}
\begin{center}
\begin{tikzpicture}[scale=0.75, transform shape]
  
  \draw[rounded corners=8pt, fill=teal!15, draw=teal, line width=1pt] 
    (0, 0) rectangle (3, 3);
  \node at (1.5, 1.5) {\Large $\Lambda_\beta$};
  
  \draw[rounded corners=8pt, fill=teal!15, draw=teal, line width=1pt] 
    (4.5, 0) rectangle (7.5, 3);
  \draw[teal, line width=1pt] (4.5, 1.5) -- (7.5, 1.5);
  \node at (6, 0.75) {\Large $\beta_{01}$};
  \node at (6, 2.25) {\Large $\beta_{00}$};
  
  \draw[rounded corners=8pt, fill=teal!15, draw=teal, line width=1pt] 
    (9, 0) rectangle (12, 3);
  \draw[teal, line width=1pt] (10.5, 0) -- (10.5, 3);
  \node at (9.75, 1.5) {\Large $\beta_{10}$};
  \node at (11.25, 1.5) {\Large $\beta_{11}$};
  
\end{tikzpicture}
\end{center}

On the other hand, Eq.~\eqref{eqD:beta-sets} does not force the following intersections to be empty. In general,
\begin{equation}\label{eqD:beta-intersections}
    \begin{aligned}
        \beta_{00} \cap \beta_{10} \neq \emptyset, &\qquad
        \beta_{00} \cap \beta_{11} \neq \emptyset, &\qquad
        \beta_{01} \cap \beta_{10} \neq \emptyset, &\qquad
        \beta_{01} \cap \beta_{11} \neq \emptyset.
    \end{aligned}
\end{equation}
\begin{center}
\begin{tikzpicture}[scale=0.75, transform shape]

    \draw[rounded corners=8pt, fill=teal!15, draw=teal, line width=1pt] 
    (0, 0) rectangle (4, 3);
  \node at (2, 1.5) {\Large $\Lambda_\beta$};

  \draw[->, line width=1.5pt] (5,1.5) -- (7,1.5);

  \draw[rounded corners=6pt, fill=teal!15, draw=teal, line width=1pt]
    (8,0) rectangle (12,3);
  \draw[teal, line width=1pt] (10,0) -- (10,3);
  \draw[teal, line width=1pt] (8,1.5) -- (12,1.5);

  \node at (9,2.25) {\large $\beta_{00}\cap\beta_{10}$};
  \node at (11,2.25) {\large $\beta_{00}\cap\beta_{11}$};
  \node at (9,0.75) {\large $\beta_{01}\cap\beta_{10}$};
  \node at (11,0.75) {\large $\beta_{01}\cap\beta_{11}$};

\end{tikzpicture}
\end{center}

Thus, each subset $\beta_{uv}$, $u,v\in\{0,1\}$ can be written as a union of mutually exclusive sets. We obtain
\begin{equation}\label{eqD:beta-unions-1}
    \begin{aligned}
        \beta_{00} =  (\beta_{00} \cap \beta_{10}) \cup  (\beta_{00} \cap \beta_{11}), &\qquad
        \beta_{01} =  (\beta_{01} \cap \beta_{10}) \cup  (\beta_{01} \cap \beta_{11})\\
        \beta_{10} =  (\beta_{00} \cap \beta_{10}) \cup  (\beta_{01} \cap \beta_{10}), &\qquad
        \beta_{11} =  (\beta_{00} \cap \beta_{11}) \cup  (\beta_{01} \cap \beta_{11})
    \end{aligned}
\end{equation}
To simplify, let us define
\begin{equation}\label{eqD:beta-defs}
    \begin{aligned}
        \beta_{1} = \beta_{00} \cap \beta_{10}, &\qquad
        \beta_{2} = \beta_{00} \cap \beta_{11}, &\qquad
        \beta_{3} = \beta_{01} \cap \beta_{10}, &\qquad
        \beta_{4} = \beta_{01} \cap \beta_{11}.
    \end{aligned}
\end{equation}
Eq.~\eqref{eqD:beta-unions-1} can be written as follows.
\begin{equation}\label{eqD:beta-unions-2}
    \begin{aligned}
        \beta_{00} =  \beta_{1} \cup \beta_{2}, \qquad
        \beta_{01} =  \beta_{3} \cup \beta_{4}\qquad
        \beta_{10} =  \beta_{1} \cup \beta_{3},\qquad
        \beta_{11} =  \beta_{2} \cup \beta_{4}.
    \end{aligned}
\end{equation}
Using the fact that if two sets $A$ and $B$ are disjoint, then $p(A\cap B)=0$, we have $p(A\cup B)=p(A)+p(B)$. Hence,

\begin{equation}\label{eqD:beta-prob-add}
    \begin{aligned}
        p(\beta_{00})= p(\beta_{1})+p(\beta_{2}), &\qquad
        p(\beta_{01})= p(\beta_{3})+p(\beta_{4}), &\qquad
        p(\beta_{10})= p(\beta_{1})+p(\beta_{3}), &\qquad
        p(\beta_{11})= p(\beta_{2})+p(\beta_{4})
    \end{aligned}
\end{equation}
Before proceeding further, we simplify the notation as follow,
\begin{equation}
\begin{aligned}
 p(a_{+},b_{+},c_{+}) &= p_{1}, &\quad p(a_{+},b_{+},c_{-}) &= p_{2}, &\quad p(a_{-},b_{+},c_{+}) &= p_{3}, &\quad p(a_{-},b_{+},c_{-}) &= p_{4},\\
 p(a_{+},b_{-},c_{+}) &= p_{5}, &\quad p(a_{+},b_{-},c_{-}) &= p_{6}, &\quad p(a_{-},b_{-},c_{+}) &= p_{7}, &\quad p(a_{-},b_{-},c_{-}) &= p_{8}.
\end{aligned}
\end{equation}
With this, the general distribution can be written as,

{\small{\begin{subequations}\label{72}
\begin{align}
p_1
&=
\sum_{\alpha_1, \beta_1} p(\alpha_1)p(\beta_1)
p(b_{+}|\alpha_1,\beta_1)\,
+
\sum_{\alpha_1, \beta_2} p(\alpha_1)p(\beta_2)
p(b_{+}|\alpha_1,\beta_2)\,
+
\sum_{\alpha_2, \beta_1} p(\alpha_2)p(\beta_1)
p(b_{+}|\alpha_2,\beta_1)\,
+
\sum_{\alpha_2, \beta_2} p(\alpha_2)p(\beta_2)
p(b_{+}|\alpha_2,\beta_2),
\\[1em]
p_2
&=
\sum_{\alpha_1, \beta_3} p(\alpha_1)p(\beta_3)
p(b_{+}|\alpha_1,\beta_3)\,
+
\sum_{\alpha_1, \beta_4} p(\alpha_1)p(\beta_4)
p(b_{+}|\alpha_1,\beta_4)\,
+
\sum_{\alpha_2, \beta_3} p(\alpha_2)p(\beta_3)
p(b_{+}|\alpha_2,\beta_3)\,
+
\sum_{\alpha_2, \beta_4} p(\alpha_2)p(\beta_4)
p(b_{+}|\alpha_2,\beta_4),
\\[1em]
p_3
&=
\sum_{\alpha_3, \beta_1} p(\alpha_3)p(\beta_1)
p(b_{+}|\alpha_3,\beta_1)\,
+
\sum_{\alpha_3, \beta_2} p(\alpha_3)p(\beta_2)
p(b_{+}|\alpha_3,\beta_2)\,
+
\sum_{\alpha_4, \beta_1} p(\alpha_4)p(\beta_1)
p(b_{+}|\alpha_4,\beta_1)\,
+
\sum_{\alpha_4, \beta_2} p(\alpha_4)p(\beta_2)
p(b_{+}|\alpha_4,\beta_2),
\\[1em]
p_4
&=
\sum_{\alpha_3, \beta_3} p(\alpha_3)p(\beta_3)
p(b_{+}|\alpha_3,\beta_3)\,
+
\sum_{\alpha_3, \beta_4} p(\alpha_3)p(\beta_4)
p(b_{+}|\alpha_3,\beta_4)\,
+
\sum_{\alpha_4, \beta_3} p(\alpha_4)p(\beta_3)
p(b_{+}|\alpha_4,\beta_3)\,
+
\sum_{\alpha_4, \beta_4} p(\alpha_4)p(\beta_4)
p(b_{+}|\alpha_4,\beta_4),
\\[1em]
p_5
&=
\sum_{\alpha_1, \beta_1} p(\alpha_1)p(\beta_1)
p(b_{-}|\alpha_1,\beta_1)\,
+
\sum_{\alpha_1, \beta_3} p(\alpha_1)p(\beta_3)
p(b_{-}|\alpha_1,\beta_3)\,
+
\sum_{\alpha_3, \beta_1} p(\alpha_3)p(\beta_1)
p(b_{-}|\alpha_3,\beta_1)\,
+
\sum_{\alpha_3, \beta_3} p(\alpha_3)p(\beta_3)
p(b_{-}|\alpha_3,\beta_3),
\\[1em]
p_6
&=
\sum_{\alpha_1, \beta_2} p(\alpha_1)p(\beta_2)
p(b_{-}|\alpha_1,\beta_2)\,
+
\sum_{\alpha_1, \beta_4} p(\alpha_1)p(\beta_4)
p(b_{-}|\alpha_1,\beta_4)\,
+
\sum_{\alpha_3, \beta_2} p(\alpha_3)p(\beta_2)
p(b_{-}|\alpha_3,\beta_2)\,
+
\sum_{\alpha_3, \beta_4} p(\alpha_3)p(\beta_4)
p(b_{-}|\alpha_3,\beta_4),
\\[1em]
p_7
&=
\sum_{\alpha_2, \beta_1} p(\alpha_2)p(\beta_1)
p(b_{-}|\alpha_2,\beta_1)\,
+
\sum_{\alpha_2, \beta_3} p(\alpha_2)p(\beta_3)
p(b_{-}|\alpha_2,\beta_3)\,
+
\sum_{\alpha_4, \beta_1} p(\alpha_4)p(\beta_1)
p(b_{-}|\alpha_4,\beta_1)\,
+
\sum_{\alpha_4, \beta_3} p(\alpha_4)p(\beta_3)
p(b_{-}|\alpha_4,\beta_3),
\\[1em]
p_8
&=
\sum_{\alpha_2, \beta_2} p(\alpha_2)p(\beta_2)
p(b_{-}|\alpha_2,\beta_2)\,
+
\sum_{\alpha_2, \beta_4} p(\alpha_2)p(\beta_4)
p(b_{-}|\alpha_2,\beta_4)\,
+
\sum_{\alpha_4, \beta_2} p(\alpha_4)p(\beta_2)
p(b_{-}|\alpha_4,\beta_2)\,
+
\sum_{\alpha_4, \beta_4} p(\alpha_4)p(\beta_4)
p(b_{-}|\alpha_4,\beta_4).
\end{align}
\end{subequations}}}

\newcommand{\gridscale}{1}              
\newcommand{\subwidth}{0.48\textwidth}  

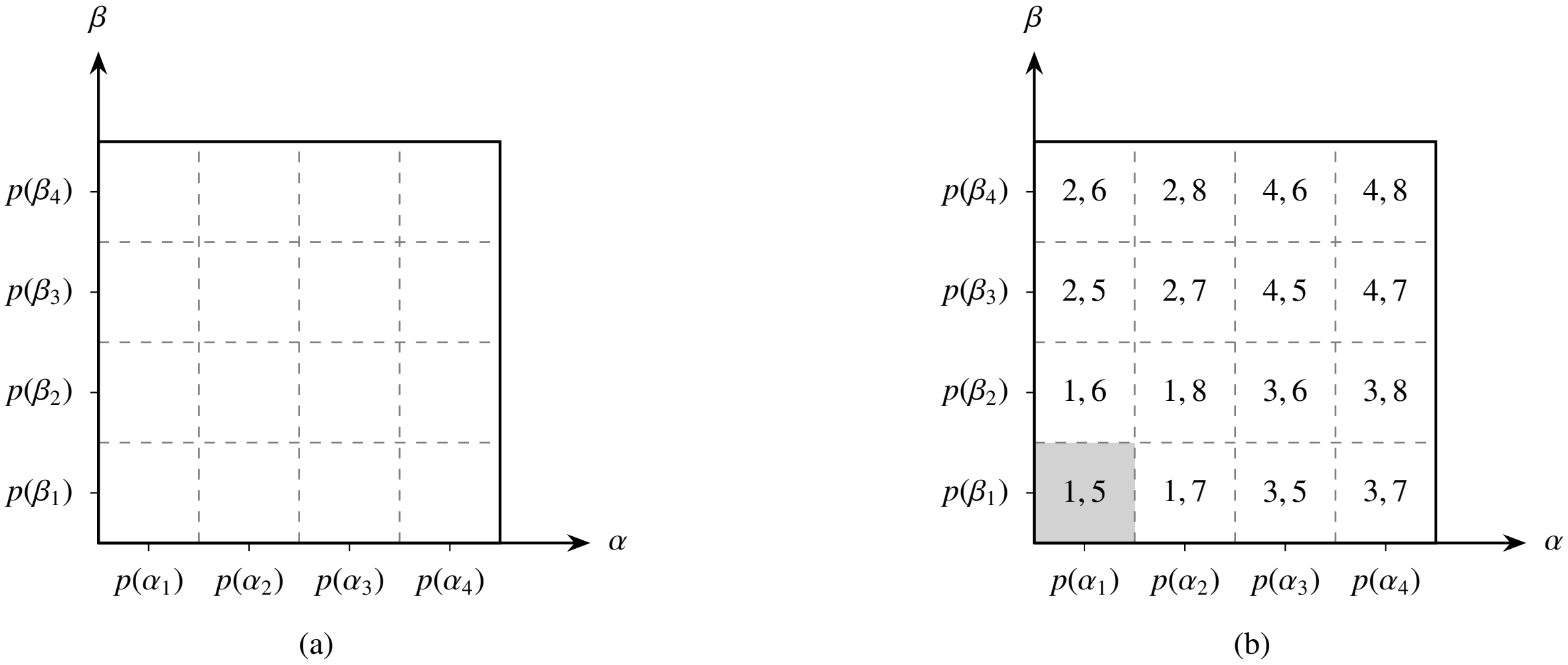
\begin{figure}[h]
  \centering

  \begin{subfigure}[b]{\subwidth}
    \centering
    \scalebox{\gridscale}{%
    \begin{tikzpicture}[>=Stealth, x=1cm, y=1cm]

      \draw[line width=0.8pt] (0,0) rectangle (4,4);

      \foreach \i in {1,2,3} {
        \draw[dashed, gray, line width=0.5pt] (\i,0) -- (\i,4);
        \draw[dashed, gray, line width=0.5pt] (0,\i) -- (4,\i);
      }

      \draw[->, line width=0.8pt] (0,0) -- (4.9,0);
      \draw[->, line width=0.8pt] (0,0) -- (0,4.9);

      \node[right=2pt] at (4.9,0) {$\alpha$};
      \node[above=2pt] at (0,4.9) {$\beta$};

      \foreach \x/\k in {0.5/1, 1.5/2, 2.5/3, 3.5/4} {
        \draw (\x,0) -- (\x,-0.08);
        \node[below=4pt] at (\x,0) {$p(\alpha_{\k})$};
      }
      \foreach \y/\k in {0.5/1, 1.5/2, 2.5/3, 3.5/4} {
        \draw (0,\y) -- (-0.08,\y);
        \node[left=4pt] at (0,\y) {$p(\beta_{\k})$};
      }

    \end{tikzpicture}%
    }
    \caption{}
    \label{fig:4a}
  \end{subfigure}
  \hfill
  \begin{subfigure}[b]{\subwidth}
    \centering
    \scalebox{\gridscale}{%
    \begin{tikzpicture}[>=Stealth, x=1cm, y=1cm]

      \fill[gray!35] (0,0) rectangle (1,1);

      \draw[line width=0.8pt] (0,0) rectangle (4,4);

      \foreach \i in {1,2,3} {
        \draw[dashed, gray, line width=0.5pt] (\i,0) -- (\i,4);
        \draw[dashed, gray, line width=0.5pt] (0,\i) -- (4,\i);
      }

      \draw[->, line width=0.8pt] (0,0) -- (4.9,0);
      \draw[->, line width=0.8pt] (0,0) -- (0,4.9);

      \node[right=2pt] at (4.9,0) {$\alpha$};
      \node[above=2pt] at (0,4.9) {$\beta$};

      \foreach \x/\k in {0.5/1, 1.5/2, 2.5/3, 3.5/4} {
        \draw (\x,0) -- (\x,-0.08);
        \node[below=4pt] at (\x,0) {$p(\alpha_{\k})$};
      }
      \foreach \y/\k in {0.5/1, 1.5/2, 2.5/3, 3.5/4} {
        \draw (0,\y) -- (-0.08,\y);
        \node[left=4pt] at (0,\y) {$p(\beta_{\k})$};
      }

      \node at (0.5,0.5) {$1,5$};
      \node at (1.5,0.5) {$1,7$};
      \node at (2.5,0.5) {$3,5$};
      \node at (3.5,0.5) {$3,7$};

      \node at (0.5,1.5) {$1,6$};
      \node at (1.5,1.5) {$1,8$};
      \node at (2.5,1.5) {$3,6$};
      \node at (3.5,1.5) {$3,8$};

      \node at (0.5,2.5) {$2,5$};
      \node at (1.5,2.5) {$2,7$};
      \node at (2.5,2.5) {$4,5$};
      \node at (3.5,2.5) {$4,7$}; 

      \node at (0.5,3.5) {$2,6$};
      \node at (1.5,3.5) {$2,8$};
      \node at (2.5,3.5) {$4,6$}; 
      \node at (3.5,3.5) {$4,8$};

    \end{tikzpicture}%
    }
    \caption{}
    \label{fig:4b}
  \end{subfigure}

  \caption{Pictorial representation of hidden-variable space. (a) Partition of the $\alpha$--$\beta$ space into $16$ non-overlapping cells. (b) Labelling of each cell by the indices $k,k'$ of the pair $(p_{k},p_{k'})$, with $p_{k}\in P_{+}$ and $p_{k'}\in P_{-}$, of probabilities that share that cell.}
  \label{fig:4}
\end{figure}

We take Alice's and Charlie's response functions to be deterministic, with any local randomness absorbed into the distributions $p(\alpha)$ and $p(\beta)$. This partitions each hidden-variable space into four pairwise disjoint subsets. For given $\alpha_i$, Alice's output is a fixed function $a_{\alpha_i}(b)$ of Bob's outcome $b\in\{b_+,b_-\}$. Similarly, for given $\beta_j$, Charlie's output is $c_{\beta_j}(b)$. Accordingly, we define the following index sets,

\begin{definition}
For each joint outcome $p_k=p(a,b,c)$, we define the index sets
\begin{equation}
I_k=\{\,i:\ a_{\alpha_i}(b)=a\,\},\qquad
J_k=\{\,j:\ c_{\beta_j}(b)=c\,\}.
\end{equation}
\end{definition}

We obtain the following sets for $k=1,\dots,8$.

The joint $\alpha$--$\beta$ space is partitioned into $16$ disjoint regions. We call each such joint region a \emph{cell} (shown as a square in Fig.~\ref{fig:4a}). Probability mass of the each cell $(i,j)$ is defined as 
\begin{equation}
\mathrm{cell}_{ij}=p(\alpha_i)\,p(\beta_j),\qquad \sum_{i,j}\mathrm{cell}_{ij}=1,
\end{equation}

For cell $(i,j)$, Bob returns $b_+$ with probability $t_{ij}\in[0,1]$ and $b_-$ with the complementary probability $1-t_{ij}$, where
\begin{equation}
    \mathrm{cell}_{ij}\,t_{ij}=\sum_{\alpha_i,\,\beta_j}p(\alpha_i)p(\beta_j)\,p(b_{+}\mid\alpha_i,\beta_j).
\end{equation}
Therefore, for every $k$ we can write
\begin{equation}\label{eq:F}
 p_k=\sum_{i\in I_k}\sum_{j\in J_k}\mathrm{cell}_{ij}\,t_{ij}\quad (k\le4),\qquad
 p_k=\sum_{i\in I_k}\sum_{j\in J_k}\mathrm{cell}_{ij}\,(1-t_{ij})\quad (k\ge5).
\end{equation}
If probability vectors $p(\alpha_i)$, $p(\beta_j)$ and numbers $t_{ij}\in[0,1]$ satisfy Eq.~\eqref{eq:F} for all $k$, then the distribution $p(a,b,c)$ is UC classical whereas any correlation that cannot be expressed in this way is UC nonclassical.

\begin{table}[h]
\centering\small
\setlength{\tabcolsep}{6pt}
\caption{Index sets $I_k$ and $J_k$ associated with each joint outcome $p_k=p(a,b,c)$.}
\label{tab:index-sets}
\begin{tabular}{@{}c|cccc|cccc@{}}
$k$ & 1&2&3&4&5&6&7&8\\\hline
$p_k$ & $(a_+,b_+,c_+)$&$(a_+,b_+,c_-)$&$(a_-,b_+,c_+)$&$(a_-,b_+,c_-)$&$(a_+,b_-,c_+)$&$(a_+,b_-,c_-)$&$(a_-,b_-,c_+)$&$(a_-,b_-,c_-)$\\
$I_k$ & $\{1,2\}$&$\{1,2\}$&$\{3,4\}$&$\{3,4\}$&$\{1,3\}$&$\{1,3\}$&$\{2,4\}$&$\{2,4\}$\\
$J_k$ & $\{1,2\}$&$\{3,4\}$&$\{1,2\}$&$\{3,4\}$&$\{1,3\}$&$\{2,4\}$&$\{1,3\}$&$\{2,4\}$
\end{tabular}
\end{table}

Next, we partition the eight probabilities based on Bob’s  outcome into two sets, $P_{+}$ and $P_{-}$. Here, $P_{+}$ represents all probabilities for which Bob outputs $b_{+}$, while $P_{-}$ represents all probabilities for which Bob outputs $b_{-}$. Accordingly, $P_{+} = \{p_{1},p_{2},p_{3},p_{4}\}$ and $P_{-} = \{p_{5},p_{6},p_{7},p_{8}\}$. Observe that any pair of probabilities in $P_{+}\times P_{-}$ has exactly one term in common of the form $p(\alpha_i)p(\beta_j)$. In other words, for every $p_{k} \in P_{+}$ and $p_{k'} \in P_{-}$, the two share a single cell $(i,j)$. As an example, $p_{1}$ and $p_{5}$ both include the term $p(\alpha_{1})p(\beta_{1})$, and thus they share the cell $(1,1)$, as highlighted in Fig.~\ref{fig:4b}. We define these cell probabilities using Table~\ref{tab:index-sets} as follows:
\begin{equation}
\mathrm{Cell}[p_{k},p_{k'}]
:= \mathrm{cell}_{ij}=p(\alpha_i)p(\beta_j),\qquad \{i\}=I_k\cap I_{k'},\quad \{j\}=J_k\cap J_{k'},
\end{equation}
for $p_k\in P_{+}$ and $p_{k'}\in P_{-}$, i.e., the unique term common to both $p_k$ and $p_{k'}$.
This pattern allows us to interpret the entire setup as a complete bipartite graph (a biclique). A complete bipartite graph is a graph whose vertices can be split into two sets, $V_1$ and $V_2$, so that no edge has both endpoints in the same set, and every possible edge between the two sets is present. Equivalently, it is a bipartite graph $(V_1, V_2, E)$ in which, for every $v_1 \in V_1$ and $v_2 \in V_2$, the edge $(v_1, v_2)$ belongs to $E$. When $|V_1| = m$ and $|V_2| = n$, the graph is denoted $K_{m,n}$. In our setting, we take $V_1 = P_{+}$, $V_2 = P_{-}$ and for every $p_{k} \in P_{+}$ and $p_{k'} \in P_{-}$, the edge $(p_{k}, p_{k'})$ is in $E$. With $m = n = 4$, the graph is $K_{4,4}$: the vertex set is $P_{+} \cup P_{-}$ with $|P_{+}| = |P_{-}| = 4$, and no edge lies within $P_{+}$ or within $P_{-}$. This results in $8$ vertices and $4 \times 4 = 16$ edges, which we refer to as cells, as illustrated in Fig.~\ref{fig:5}.

On this view, the problem of classicality becomes a supply-and-demand model: the observed probabilities $\{p_k\}_{k=1,..,8}$ constitute the demand, while the cell probabilities $\mathrm{Cell}[p_{k},p_{k'}]$ associated with edges provide the supply. Each edge $(p_{k}, p_{k'})$, connecting two observed probabilities $p_k$ and $p_{k'}$, is constrained to allocate its probability mass $\mathrm{Cell}[p_{k},p_{k'}]$ only to those two probabilities. Motivated by classical supply--demand theorem\cite{Gale1957}, for this bipartite graph we obtain necessary and sufficient conditions for feasibility, as stated in the following theorem.
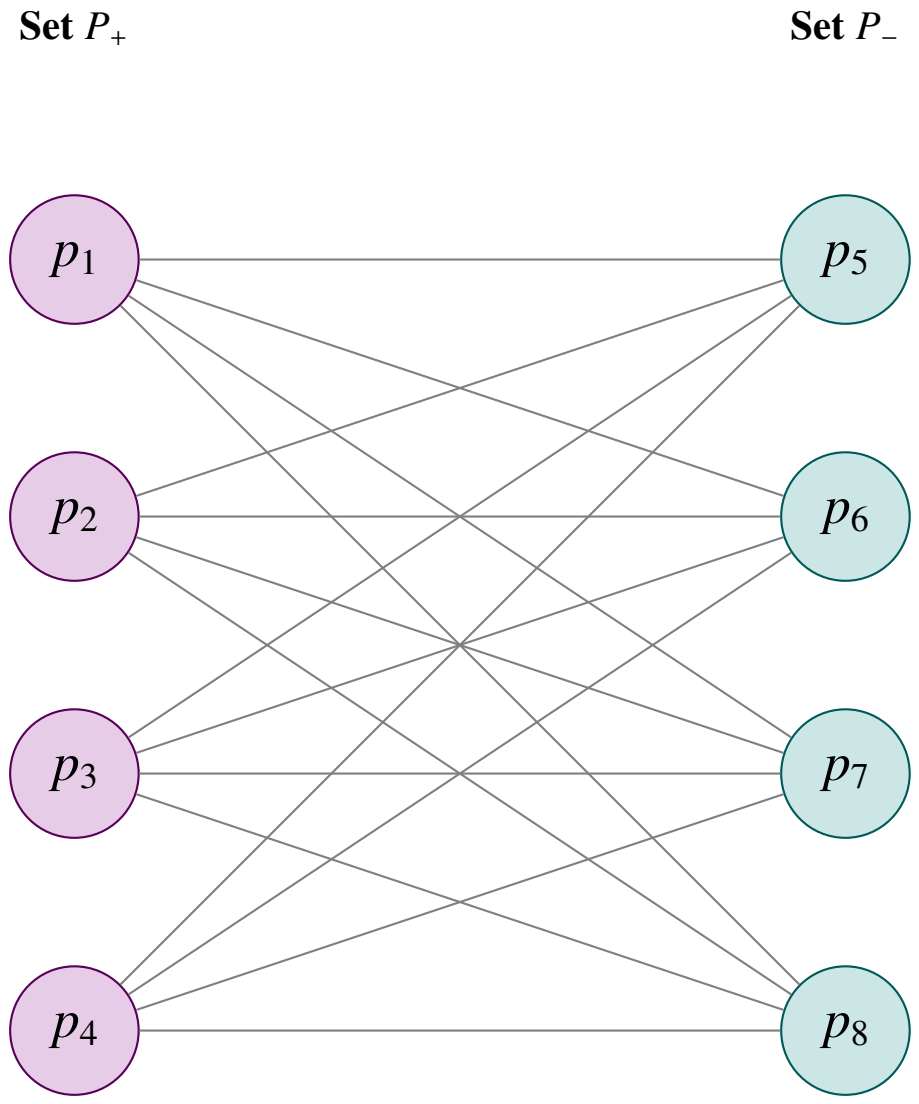
\begin{figure}[t]
\centering
\begin{tikzpicture}[
  scale=0.85, transform shape,
  every node/.style={circle, draw, minimum size=10mm, font=\large},
  setA/.style={fill=violet!20, draw=violet!70!black},
  setB/.style={fill=teal!20,   draw=teal!70!black}
]
  \foreach \i in {1,2,3,4} {
    \node[setA] (p\i) at (0,{-2*\i}) {$p_{\i}$};
  }

  \foreach \k [evaluate=\k as \j using int(\k+4)] in {1,2,3,4} {
    \node[setB] (p\j) at (6,{-2*\k}) {$p_{\j}$};
  }

  \foreach \i in {1,2,3,4} {
    \foreach \j in {5,6,7,8} {
      \draw[gray] (p\i) -- (p\j);
    }
  }

  \node[draw=none, fill=none, font=\bfseries] at (0,-0.2) {Set $P_{+}$};
  \node[draw=none, fill=none, font=\bfseries] at (6,-0.2) {Set $P_{-}$};
\end{tikzpicture}
\caption{Complete bipartite graph between $P_{+}=\{p_1,p_2,p_3,p_4\}$ and $P_{-}=\{p_5,p_6,p_7,p_8\}$: Every element in $P_{+}$ is joined with every element in $P_{-}$. Each edge represents the common term shared by the two probabilities.}
\label{fig:5}
\end{figure}
\begin{theorem}
A distribution $p(a,b,c)$ is UC classical if and only if there exist probability vectors $\{p(\alpha_i)\}_{i=1,..,4}$ and $\{p(\beta_j)\}_{j=1,..,4}$ such that for all $E_{+}\subseteq P_+$ and $E_{-}\subseteq P_-$
\begin{equation}\label{eq:T}
\sum_{e_{+}\in E_{+}}\sum_{e_{-}\in E_{-}}\mathrm{Cell}[e_{+},e_{-}]\ \le\ \sum_{e_{+}\in E_{+}}e_{+}+\sum_{e_{-}\in E_{-}}e_{-}.
\end{equation}
\end{theorem}
\begin{proof}
This proof has two parts. First, for the necessary condition we have to prove that if an observed probability distribution is classical \emph{i.e.}, it satisfies Eq.~\eqref{eq:F}, then it would definitely satisfies the condition Eq.~\eqref{eq:T}. Conversely, for sufficient condition we have to prove that if the distribution is nonclassical \emph{i.e.}, it violates Eq.~\eqref{eq:F}, then it would definitely violate the necessary condition Eq.~\eqref{eq:T} for every choice of $\{p(\alpha_i)\}_{i=1,..,4}$ and $\{p(\beta_j)\}_{j=1,..,4}$, i.e., for each such choice at least one pair $(E_{+},E_{-})$ violates Eq.~\eqref{eq:T}.

Let $\mathbb{P}\equiv\{p_k\}_{k=1}^{8}$ denote an observed probability distribution and let $\tilde{\mathbb{P}}\equiv\{\tilde{p}_k\}_{k=1}^{8}\in\mathcal{C}$ denote a distribution in the set $\mathcal{C}$ of all admissible classical distributions that satisfy Eq.~\eqref{eq:F}. The total gap between these two distributions is defined as

\begin{eqnarray}\label{Eq:Gap}
       G(\mathbb{P})=\sum_{k=1}^8 \lvert p_k-\tilde{p}_k\rvert \equiv \sum_{k=1}^8 \lvert g(p_k)\rvert,
\end{eqnarray}
where \(g(p_k)=p_k-\tilde{p}_k\) be the gap of individual $p_k$.
Since $\sum_{k=1}^8 p_k=\sum_{k=1}^8 \tilde{p}_k =1$ for any valid probability distribution, it follows that
\begin{eqnarray}
    \sum_{k=1}^8 g(p_k)=0
\end{eqnarray}

If $g(p_{k})>0$, the model underestimates $p_{k}$ (i.e., $\tilde{p}_{k}<p_{k}$); if $g(p_{k})<0$, the model overestimates $p_{k}$ (i.e., $\tilde{p}_{k}>p_{k}$).

\textbf{Necessary condition:} If a distribution is UC classical, then there exist vectors $\{p(\alpha_i)\}_{i=1,..,4}$, $\{p(\beta_j)\}_{j=1,..,4}$ and Bob's response functions $t_{ij}$ such that $\tilde{p}_{k}=p_{k}\ \forall k\in\{1,\dots,8\}$, equivalently, Eq.~\eqref{eq:F} holds.
Consider, any subsets $E_{+}\subseteq P_{+}$ and $E_{-}\subseteq P_{-}$. For $e_{+}\in E_{+}$ and $e_{-}\in E_{-}$, we can write the following directly from Eq.~\eqref{eq:F},
\begin{equation}
    \sum_{e_{+}\in E_{+}}\sum_{e_{-}\in E_{-}}\mathrm{Cell}[e_{+},e_{-}] + \text{(remaining terms)}
    = \sum_{e_{+}\in E_{+}} e_{+} + \sum_{e_{-}\in E_{-}} e_{-}.
\end{equation}
The \emph{remaining terms} involve only $p(\alpha_i)$, $p(\beta_j)$ and Bob's response functions $t_{ij}$, and are therefore nonnegative. This proves the Eq.~\eqref{eq:T} as  the necessary condition for UC classicality.

\textbf{ Sufficient condition:} Conversely, we have to show that Eq.~\eqref{eq:T} is sufficient for classicality: for a given distribution $\mathbb{P}$, if there are choices of $\{p(\alpha_i)\}_{i=1,..,4}$ and $\{p(\beta_j)\}_{j=1,..,4}$ that  satisfy Eq.~\eqref{eq:T}, then the distribution $\mathbb{P}$ can be represented by a UC-classical model, thereby satisfy Eq.~\eqref{eq:F}. In particular, one can choose Bob's response functions $t_{ij}$ so that the probability mass contributed by each cell mass is split consistently between adjacent vertices in $P_+$ and $P_-$, yielding $p_k=\tilde{p}_k\ \forall k\in\{1,\dots,8\}$; equivalently, Eq.~\eqref{eq:F} holds. We prove this by contraposition, i.e., we show that if $\mathbb{P}$ is nonclassical, then Eq.~\eqref{eq:T} is violated for every choice of $\{p(\alpha_i)\}_{i=1,..,4}$ and $\{p(\beta_j)\}_{j=1,..,4}$.

If the observed distribution $\mathbb{P}$ is nonclassical, Bob's response functions cannot be split consistently between adjacent vertices in $P_+$ and $P_-$, regardless of how $\{p(\alpha_i)\}_{i=1,..,4}$ and $\{p(\beta_j)\}_{j=1,..,4}$ are chosen.
The following proposition establishes that when no consistent splitting is possible one can always define a set of observational probabilities $\mathcal{R}$ that leads to the violation of Eq.~\eqref{eq:T}.

\begin{proposition}\label{pro:R}
Let $\mathbb{P}_{\mathrm{nc}}\equiv\{p_k\}_{k=1}^{8}$ be a observed nonclassical distribution, fix arbitrary probability vectors $\{p(\alpha_i)\}_{i=1,..,4}$ and $\{p(\beta_j)\}_{j=1,..,4}$, and let $\{\tilde{p}_k\}$ denote its closest classical distribution generated by these cell probabilities, obtained by choosing Bob's response functions $(t_{ij})\in[0,1]^{16}$ to minimize the total gap $G(\mathbb{P}_{\mathrm{nc}})$. Then,
\begin{enumerate}
\item There exists an observational probability $p^*\in \mathbb{P}_{\mathrm{nc}}$ with $g(p^*)>0$.
\item  Let $\mathcal{R}\subset \mathbb{P}_{\mathrm{nc}}$ be the smallest set of observational probabilities such that (i) $p^*\in\mathcal{R}$, and (ii) if $p_k\in\mathcal{R}$ and the cell, $\mathrm{Cell}[p_{k},p_{k'}]$ shared by $p_k$ and $p_{k'}$ allocates a positive amount of probability  mass to $p_{k'}$, then $p_{k'}\in\mathcal{R}${; equivalently, $\mathcal{R}$ consists of $p^*$ and every $p_k$ for which there is a chain $p^*=p_{k_0}\to p_{k_1}\to\cdots\to p_{k_n}=p_k$ such that, for each $\ell=1,\dots,n$, the cell shared by $p_{k_{\ell-1}}$ and $p_{k_\ell}$ allocates a positive amount of mass to $p_{k_\ell}$}. Then every observational probability $p_k$ in $\mathcal{R}$ has a nonnegative gap; in other words, 
\begin{equation}
     g(p_k)\ge 0\qquad \forall\, p_k\in \mathcal{R}.
\end{equation}
\end{enumerate}
\end{proposition}
\begin{proof}
 The proof of the first part is trivial. Since the distribution is nonclassical, the total gap $G(\mathbb{P}_{\mathrm{nc}})$ is strictly nonzero. Since $\sum_{k=1}^8 g(p_k)=0$, there exists some observational probability $p^*$ with a positive gap, $g(p^*)>0$. 
 
We prove the second part by contradiction. Suppose there exists an element $p_k\in \mathcal{R}$ for which the gap is negative, $g(p_k)<0$. By construction, $\mathcal{R}$ is the set of vertices for which there exists a chain that connects them to $p^*$. Choose a shortest such chain from $p^*$ to $p_k$,
\begin{equation}\label{Eq:chain}
    p^*=p_{k_0}\to p_{k_1}\to\cdots\to p_{k_n}=p_k,\qquad p_{k_\ell}\in\mathcal{R},
\end{equation}

where for each $\ell=1,\dots,n$, the cell shared by $p_{k_{\ell-1}}$ and $p_{k_{\ell}}$ allocates a positive amount of mass $\delta_\ell$ to $p_{k_{\ell}}$, where, $\delta_\ell>0$.
Let
\begin{equation}
    \varepsilon:=\min\bigl\{g(p^*),\,-g(p_k),\,\delta_1,\dots,\delta_n\bigr\}.
\end{equation}
We choose $\varepsilon$ as the minimum of these quantities so that the same $\varepsilon$ simultaneously respects all constraints needed for a valid re-allocation of mass along the chain. In particular, $\varepsilon>0$ and
\begin{enumerate}
\item[(a)] By definition $g(p^*)>0$ and by assumption $g(p_k)<0$, both the gaps  $g(p^*)$ and $g(p_k)$ must move towards $0$. Thereby, $\varepsilon$ should satisfy $\varepsilon\le g(p^*)$ and $\varepsilon\le -g(p_k)$, shifting $\varepsilon$ units of mass from $p_{k}$ to $p^*$ decreases the positive gap $g(p^*)$ and increases the negative gap $g(p_k)$, and neither crosses $0$.

\item[(b)]  Since, the cell shared by $p_{k_{\ell-1}}$ and $p_{k_{\ell}}$ allocates  only $\delta_\ell$ amount of probability mass to $p_{k_\ell}$, so we can take away at most $\delta_\ell$ from it, thereby, $\varepsilon\le \delta_\ell$ for every $l$ with $1\le \ell\le n$. It decrease the amount sent to $p_{k_{\ell}}$ by $\varepsilon$ and increase the amount sent to $p_{k_{\ell-1}}$ by $\varepsilon$.
\end{enumerate}

Implementing this mass shifting simultaneously in every cell on the chain Eq.~\eqref{Eq:chain}, updates the classical probabilities at the vertices of the chain. This increases $\tilde p_{k_0}$ by $\varepsilon$ and decreases $\tilde p_{k_n}$  by $\varepsilon$
and every intermediate $\tilde p_{k_\ell}$ (for $0<\ell<n$) is unchanged (it loses $\varepsilon$ from the incoming cell but gains $\varepsilon$ from the outgoing cell). Hence the new gaps satisfy,
\begin{equation}
     g(p^*)\mapsto g(p^*)-\varepsilon,\qquad g(p_k)\mapsto g(p_k)+\varepsilon,
\end{equation}
and all other gaps are unchanged. By (a), the signs of these two gaps do not change, so $|g(p^*)|$ decreases by $\varepsilon$ and $|g(p_k)|$ decreases by $\varepsilon$. Therefore, total gap $G(\mathbb{P}_{\mathrm{nc}})=\sum_{k=1}^{8}|g(p_k)|$ decreases by $2\varepsilon$, contradicting the choice of response functions $(t_{ij})$ minimizing $G(\mathbb{P}_{\mathrm{nc}})$. This contradiction shows that such $p_k\in\mathcal{R}$ with $g(p_{k})<0$ does not exist.
\end{proof}

Proposition~\ref{pro:R} captures a simple mass-shifting idea: if a vertex $p^*$ has a deficit and there is a directed chain of cells leading to a vertex with surplus mass, then we can move a small amount of mass back along the chain. This reduces the gaps at the two ends and does not change the gaps of the intermediate vertices, so the total gap decreases. That cannot happen, since the response functions were chosen to minimize the total gap. We now prove the following lemma about the set $\mathcal{R}$, relating the total probability of its elements to the probability mass of the cells incident to $\mathcal{R}$.

\begin{lemma}\label{lem:3}
For a nonclassical distribution $\mathbb{P}_{\mathrm{nc}}$ and set $\mathcal{R}$ in Proposition~\ref{pro:R},{
\begin{equation}
\sum_{p_k\in\mathcal{R}} p_k \;>\; M(\mathcal{R}),
\end{equation}}
where
\begin{equation}
M(\mathcal{R}) 
:= \sum_{p_{k}\in P_{+}}\sum_{p_{k'}\in P_{-}} \mathbf{1}\{p_{k}\in\mathcal{R}\ \text{or}\ p_{k'}\in\mathcal{R}\}\,\mathrm{Cell}[p_{k},p_{k'}]
\end{equation}
denotes the total probability mass assigned to those cells (edges) that have at least one endpoint in $\mathcal{R}$. Here, $\mathbf{1}\{\cdot\}$ is the indicator function: it takes the value $1$ when the condition inside the braces is true and $0$ otherwise.
\end{lemma}

\begin{proof}
 By Proposition~\ref{pro:R}, we have $g(p_k)\ge 0$ for all $p_k\in\mathcal{R}$, and in particular $g(p^*)>0$ with $p^*\in\mathcal{R}$. Adding the gaps over $\mathcal{R}$ gives that the total observed probability of $\mathcal{R}$ is strictly larger than what the closest classical model produces for it:
\begin{equation}\label{102}
    \sum_{p_k\in \mathcal{R}} p_k\ >\ \sum_{p_k\in \mathcal{R}} \tilde{p}_k.
\end{equation}

The probabilities in $\mathcal{R}$ receive their mass only from cells that contain an element of $\mathcal{R}$; hence $\sum_{p_k\in \mathcal{R}}\tilde{p}_k\le M(\mathcal{R})$. Consider a cell with one end in $\mathcal{R}$ and the other end outside $\mathcal{R}$: if it sent a positive amount to the outside end, that end would belong to $\mathcal{R}$ by property (ii), which is false. So the cell sends all of its probability mass to the end in $\mathcal{R}$. Hence every cell that contains an element of $\mathcal{R}$ sends all of its probability mass into $\mathcal{R}$, and $\sum_{p_k\in \mathcal{R}}\tilde{p}_k=M(\mathcal{R})$. Using Eq.~\eqref{102}, we get
\begin{equation}
    \sum_{p_k\in \mathcal{R}} p_k\ >\ M(\mathcal{R}).
\end{equation}
\end{proof}

Let $E_{+}$ be the probabilities of $P_+$ outside $\mathcal{R}$ and $E_{-}$ the probabilities of $P_-$ outside $\mathcal{R}$. The cells that contain no element of $\mathcal{R}$ are exactly the cells joining a probability of $E_{+}$ with a probability of $E_{-}$. All cells together have probability $1$, so these cells have total probability
\begin{equation}\label{105}
    \sum_{e_{+}\in E_{+}}\sum_{e_{-}\in E_{-}}\mathrm{Cell}[e_{+},e_{-}]=1-M(\mathcal{R}).
\end{equation}
Since the eight observational probabilities sum to $1$, it follows from Lemma~\ref{lem:3} that
\begin{equation}
    \sum_{e_{+}\in E_{+}}e_{+}+\sum_{e_{-}\in E_{-}}e_{-}=1-\sum_{p_k\in \mathcal{R}}p_k\ <\ 1-M(\mathcal{R}).
\end{equation}
Which by Eq.~\eqref{105} implies,
\begin{equation}
    \sum_{e_{+}\in E_{+}}\sum_{e_{-}\in E_{-}}\mathrm{Cell}[e_{+},e_{-}] \ >\   \sum_{e_{+}\in E_{+}}e_{+}+\sum_{e_{-}\in E_{-}}e_{-} 
\end{equation}

So the cells joining $E_{+}$ and $E_{-}$ have more probability than the probabilities in $E_{+}$ and $E_{-}$ together. Hence Eq.~\eqref{eq:T} is violated for the fixed choice of $\{p(\alpha_i)\}_{i=1,..,4}$ and $\{p(\beta_j)\}_{j=1,..,4}$. Since this choice was arbitrary, no choice of cell probabilities satisfies Eq.~\eqref{eq:T} for all $E_{+}\subseteq P_{+}$ and $E_{-}\subseteq P_{-}$. By contraposition, any nonclassical distribution, $\mathbb{P}_{\mathrm{nc}}$ violates Eq.~\eqref{eq:T}, thereby Eq.~\eqref{eq:T} is sufficient condition for classicality. This completes the proof.
\end{proof}

Since both $E_{+}$ and $E_{-}$ can be chosen as any of the $2^{4}=16$ possible subsets of the four observational probabilities in $P_{+}$ and $P_{-}$, respectively, Eq.~\eqref{eq:T} includes $256$ inequalities, each having the form (cell probability masses) $\leq$ (elements of $E_{+}$, $E_{-}$). Not every inequality is informative. When either $E_{+}$ or $E_{-}$ is empty, the left-hand side vanishes while the right-hand side is $\geq 0$, yielding 31 positivity constraints. If instead $E_{+}=P_{+}$ and $E_{-}=P_{-}$ equals the full set of observational probabilities, then the inequality reduces to $1 \leq 1$ by normalization. Therefore, no more than $224$ inequalities provide nontrivial information about the classical--nonclassical distinction. These $224$ inequalities can be further reduced to $15$ symmetry classes. One member of each symmetry class is given below.

\begingroup
\allowdisplaybreaks[4] 
\setlength{\jot}{0.25em} 
\begin{subequations}
\begin{align}
&p(\alpha_{1})p(\beta_{1}) \leq p_{1}+p_{5}\\
&p(\alpha_{1})p(\beta_{1}) + p(\alpha_{1})p(\beta_{3})\leq p_{1}+p_{2}+p_{5}\\
&p(\alpha_{1})p(\beta_{3}) + p(\alpha_{3})p(\beta_{1})\leq p_{2}+p_{3}+p_{5}\\
&p(\alpha_{1})p(\beta_{1})+ p(\alpha_{1})p(\beta_{3}) + p(\alpha_{3})p(\beta_{1})\leq p_{1}+p_{2}+p_{3}+p_{5}\\
&p(\alpha_{1})p(\beta_{3}) + p(\alpha_{1})p(\beta_{4}) + p(\alpha_{3})p(\beta_{1}) + p(\alpha_{3})p(\beta_{2})\leq p_{2}+p_{3}+p_{5}+p_{6}\\
&p(\alpha_{1})p(\beta_{1}) + p(\alpha_{1})p(\beta_{2}) + p(\alpha_{1})p(\beta_{3}) + p(\alpha_{1})p(\beta_{4})\leq p_{1}+p_{2}+p_{5}+p_{6}\\
&p(\alpha_{1})p(\beta_{1}) + p(\alpha_{1})p(\beta_{2}) + p(\alpha_{3})p(\beta_{1}) + p(\alpha_{3})p(\beta_{2})\leq p_{1}+p_{3}+p_{5}+p_{6}\\
&p(\alpha_{1})p(\beta_{4}) + p(\alpha_{2})p(\beta_{3}) + p(\alpha_{3})p(\beta_{2}) + p(\alpha_{4})p(\beta_{1})\leq p_{2}+p_{3}+p_{6}+p_{7}\\
&p(\alpha_{1})p(\beta_{1}) + p(\alpha_{1})p(\beta_{2}) + p(\alpha_{1})p(\beta_{3}) + p(\alpha_{1})p(\beta_{4}) + p(\alpha_{3})p(\beta_{1}) + p(\alpha_{3})p(\beta_{2})\nonumber \\
&\leq p_{1}+p_{2}+p_{3}+p_{5}+p_{6}\\
&p(\alpha_{1})p(\beta_{2}) + p(\alpha_{2})p(\beta_{1}) + p(\alpha_{1})p(\beta_{4}) + p(\alpha_{2})p(\beta_{3}) + p(\alpha_{3})p(\beta_{2}) + p(\alpha_{4})p(\beta_{1})\nonumber\\
&\leq p_{1}+p_{2}+p_{3}+p_{6}+p_{7}\\
&p(\alpha_{1})p(\beta_{1}) + p(\alpha_{1})p(\beta_{3}) + p(\alpha_{3})p(\beta_{1}) + p(\alpha_{3})p(\beta_{3})\leq p_{1}+p_{2}+p_{3}+p_{4}+p_{5}\\
&p(\alpha_{1})p(\beta_{1}) + p(\alpha_{1})p(\beta_{2}) + p(\alpha_{2})p(\beta_{1}) + p(\alpha_{1})p(\beta_{3}) + p(\alpha_{1})p(\beta_{4}) + p(\alpha_{2})p(\beta_{3}) + p(\alpha_{3})p(\beta_{1}) + p(\alpha_{3})p(\beta_{2})\nonumber \\
&+ p(\alpha_{4})p(\beta_{1}) \leq p_{1}+p_{2}+p_{3}+p_{5}+p_{6}+p_{7}\\
&p(\alpha_{1})p(\beta_{1}) + p(\alpha_{1})p(\beta_{2}) + p(\alpha_{1})p(\beta_{3}) + p(\alpha_{1})p(\beta_{4}) + p(\alpha_{3})p(\beta_{1}) + p(\alpha_{3})p(\beta_{2}) + p(\alpha_{3})p(\beta_{3}) + p(\alpha_{3})p(\beta_{4})\nonumber \\ %
&\leq p_{1}+p_{2}+p_{3}+p_{4}+p_{5}+p_{6}\\
&p(\alpha_{1})p(\beta_{2}) + p(\alpha_{2})p(\beta_{1}) + p(\alpha_{1})p(\beta_{4}) + p(\alpha_{2})p(\beta_{3}) + p(\alpha_{3})p(\beta_{2}) + p(\alpha_{4})p(\beta_{1}) + p(\alpha_{4})p(\beta_{3}) + p(\alpha_{3})p(\beta_{4})\nonumber \\ %
&\leq p_{1}+p_{2}+p_{3}+p_{4}+p_{6}+p_{7}\\
&p(\alpha_{1})p(\beta_{1}) + p(\alpha_{1})p(\beta_{2}) + p(\alpha_{2})p(\beta_{1}) + p(\alpha_{1})p(\beta_{3}) + p(\alpha_{1})p(\beta_{4}) + p(\alpha_{2})p(\beta_{3}) + p(\alpha_{3})p(\beta_{1}) + p(\alpha_{3})p(\beta_{2}) \nonumber \\ 
&+p(\alpha_{4})p(\beta_{1}) + p(\alpha_{3})p(\beta_{3}) + p(\alpha_{3})p(\beta_{4}) + p(\alpha_{4})p(\beta_{3}) \leq p_{1}+p_{2}+p_{3}+p_{4}+p_{5}+p_{6}+p_{7} %
\end{align}
\end{subequations}
\endgroup

Note that Bob’s response function has been completely eliminated. For any distribution in which we can choose $\{p(\alpha_i)\}_{i=1,..,4}$ and $\{p(\beta_j)\}_{j=1,..,4}$ that satisfy positivity and normalization, and for which these parameters obey all $224$ inequalities of Eq.~\eqref{eq:T} simultaneously, i.e., every member of the $15$ symmetry classes. The remaining members of a class follow from its representative by relabeling Alice's outcome for $b_+$ or for $b_-$, relabeling Charlie's outcome for $b_+$ or for $b_-$, exchanging Alice and Charlie, or exchanging $b_+$ and $b_-$, together with the induced permutation of the $p_k$ and of the labels $\alpha_i,\beta_j$, the distribution is UC classical; if not, it is UC nonclassical. Hence, by positivity and normalization of hidden-variable block probabilities, the problem effectively boils down to determining whether one can pick six free variables that satisfy all $224$ of these inequalities or not.

\section{Deterministic classical strategies}\label{app:D}

In this section we present explicit UC-classical realizations for the scenario where both sources provide maximally entangled states and Alice and Charlie perform symmetric measurements.
We first provide closed-form deterministic strategies reproducing the corresponding distributions for $\theta=0^{\circ}$ and for $\theta\in[39.71^{\circ},45^{\circ}]$.
We then give a concrete numerical example, namely a classical distribution with $\mathcal{I'}=2.603$ in Ref.~\cite{Lauand2025} together with one classical strategy that reproduces it up to machine precision.
\subsection{Classical deterministic strategies for $\theta = 0^{\circ}$ and  for $\theta\in[39.71^{\circ},45^{\circ}]$}
We present explicit classical deterministic strategies, specified by the nonzero weights $r_i$ and $s_j$, that reproduce the quantum distributions for the scenario where both sources supply maximally entangled states(i.e., $\phi_1=\phi_2=45^{\circ}$) and Alice and Charlie perform symmetric measurements(i.e., $\chi=0^{\circ}$).
For $\theta=0^{\circ}$, the classical strategy that reproduces the observed quantum distribution is $r_1=r_3=\tfrac{1}{4}$, $r_4=\tfrac{1}{2}$, $s_{3}=s_{28}=\tfrac{1}{4}$, and $s_{45}=\tfrac{1}{2}$. For $\theta\in[39.71^{\circ},45^{\circ}]$, the corresponding classical strategies are as follows.
\begin{gather}
\begin{aligned}
 r_1 &= \frac{\cos 2\theta+1}{8}, &
 r_2 &= \frac{3-\cos 2\theta}{8}, &
 r_3 &= \frac{3-\cos 2\theta}{8}, &
 r_4 &= \frac{\cos 2\theta+1}{8},
\end{aligned}\notag\\
\begin{aligned}
 s_{13} &= \frac{1-\sin 2\theta}{2\bigl(3-\cos 2\theta\bigr)}, &
 s_{28} &= \frac{1-\sin 2\theta}{2\bigl(1+\cos 2\theta\bigr)}, &
 s_{34} &= \frac{1-\cos 2\theta}{3-\cos 2\theta}, &
 s_{45} &= \frac{1+\cos 2\theta}{2\bigl(3-\cos 2\theta\bigr)},
\end{aligned}\label{eqD:4c}\\
\begin{aligned}
 s_{15} &= \frac{2\sin 2\theta+3\cos 2\theta-\cos^2 2\theta-2}
 {\bigl(3-\cos 2\theta\bigr)\bigl(1+\cos 2\theta\bigr)}, &
 s_{57} &= \frac{\cos 2\theta+2\sin 2\theta-1}
 {\bigl(3-\cos 2\theta\bigr)\bigl(1+\cos 2\theta\bigr)}, &
 s_{60} &= \frac{\cos^2 2\theta-6\cos 2\theta-4\sin 2\theta+5}
 {2\bigl(3-\cos 2\theta\bigr)\bigl(1+\cos 2\theta\bigr)}.
\end{aligned}\notag
\end{gather}
Inserting Eq.~\eqref{eqD:4c} into Eq.~\eqref{eqC:1} yields closed-form expressions for all distributions that are classical, i.e., that can be explained by the strategies described above.

\subsection{Classical distribution and corresponding deterministic strategy for $\mathcal{I'}=2.603$}
We find that the reported classical bound $\mathcal{I}'\leq 2.562$ in Ref.~\cite{Lauand2025} is incorrect. The correct classical bound is $\mathcal{I}'\leq 2.603$. Here, we provide an explicit UC-classical probability distribution achieving $\mathcal{I'}=2.603$, together with one deterministic classical strategy that reproduces it.
The nonzero probabilities of the distribution are
\begin{equation}\label{PD}
\begin{aligned}
 p(a_{+},b_{+},c_{+}) &= 0.12587516285373132, \quad
 p(a_{-},b_{+},c_{-}) &= 0.12587516291500994, \quad
 p(a_{+},b_{-},c_{+}) &= 0.24912483715224998, \\
 p(a_{+},b_{-},c_{-}) &= 0.08204702483610336, \quad
 p(a_{-},b_{-},c_{+}) &= 0.1679529752604303, \quad
 p(a_{-},b_{-},c_{-}) &= 0.24912483698247523,
\end{aligned}
\end{equation}
with all remaining entries equal to $0$. The purpose of providing numbers up to 16 digits is to demonstrate that this distribution can be generated up to machine precision. One classical strategy reproducing this distribution is specified by
\begin{equation}\label{CE}
\begin{aligned}
 &r_1=0.3547877581726708,\quad r_2=0.2986424550347095,\quad r_3=0.1156290890606792,\quad r_4=0.2309406977319405,\\
 &s_{15}=0.3547900398312769,\quad s_{44}=0.4871611700694380,\quad s_{45}=0.0424219828669868,\quad s_{57}=0.1156268072322985.
\end{aligned}
\end{equation}
Substituting the values of $r_i$ and $s_j$ from Eq.~\eqref{CE} into Eq.~\eqref{eqC:1} reproduces exactly the distribution in Eq.~\eqref{PD}. 

\end{document}